\documentclass[10pt,conference]{IEEEtran}
\usepackage{cite}
\usepackage[T1]{fontenc}
\usepackage{graphicx}
\usepackage{adjustbox}
\usepackage{amsmath,amssymb}
\usepackage{booktabs}
\usepackage[table]{xcolor}
\usepackage{url}
\usepackage{placeins,multicol}
\usepackage{tikz}
\usetikzlibrary{calc,arrows.meta,fit,backgrounds}
\usepackage{fontawesome5}
\definecolor{cBlockFill}{RGB}{224,234,247}
\definecolor{cBlockLine}{RGB}{49,103,170}
\definecolor{cActiveFill}{RGB}{252,240,216}
\definecolor{cActiveLine}{RGB}{194,142,34}
\definecolor{cCheckFill}{RGB}{238,239,241}
\definecolor{cCheckLine}{RGB}{124,129,137}
\definecolor{cStopFill}{RGB}{219,239,230}
\definecolor{cStopLine}{RGB}{42,140,94}
\usepackage{listings}
\usepackage{algorithm}
\usepackage{algpseudocode}
\lstdefinelanguage{PRISM}{
  morekeywords={csg, mdp, dtmc, ctmc, smg, module, endmodule, player, endplayer,
                init, true, false, const, global, formula, label, rewards, endrewards,
                int, bool, double, system, endsystem, min, max},
  sensitive=true,
  morecomment=[l]{//},
  morecomment=[s]{/*}{*/},
}
\lstdefinestyle{prism}{
  language=PRISM,
  basicstyle=\ttfamily\footnotesize,
  keywordstyle=\bfseries\color{blue!45!black},
  commentstyle=\itshape\color{gray!70!black},
  backgroundcolor=\color{gray!6},
  frame=single,
  framerule=0.2pt,
  rulecolor=\color{gray!40},
  xleftmargin=6pt,
  xrightmargin=6pt,
  framesep=4pt,
  aboveskip=6pt,
  belowskip=4pt,
  showstringspaces=false,
  columns=fullflexible,
  breaklines=true,
  breakatwhitespace=false,
  keepspaces=true,
  upquote=true,
  escapeinside={(*@}{@*)},
}

\usepackage[hidelinks]{hyperref}
\hypersetup{pdftitle={Symmetry Reduction for Concurrent Stochastic Games},pdfauthor={Alexandros Evangelidis and David Parker}}
\newcommand{\repf}{\mathsf{rep}}
\newcommand{\Unmod}{Unmodified}
\newcommand{\NoRed}{No reduction}

\newtheorem{thm}{Theorem}[section]

\newtheorem{cor}[thm]{Corollary}
\newtheorem{prop}[thm]{Proposition}
\newtheorem{defn}[thm]{Definition}

\newenvironment{proof}{\begin{IEEEproof}}{\end{IEEEproof}}
\newcommand{\qed}{\hfill\IEEEQEDhere}

\newcommand{\prismbad}[1]{\begingroup\setlength{\fboxsep}{1pt}\smash{\colorbox{red!22}{#1}}\endgroup}
\newcommand{\prismgood}[1]{\begingroup\setlength{\fboxsep}{1pt}\smash{\colorbox{green!25}{#1}}\endgroup}
\newcommand{\failtag}{\textbf{$\times$~Fails}}
\newcommand{\passtag}{\textbf{$\checkmark$~Passes}}

\begin{document}
\title{Symmetry Reduction for\\ Concurrent Stochastic Games}
\author{\IEEEauthorblockN{Alexandros Evangelidis}
\IEEEauthorblockA{\textit{University of York}\\
York, UK\\
alexandros.evangelidis@york.ac.uk}
\and
\IEEEauthorblockN{David Parker}
\IEEEauthorblockA{\textit{University of Oxford}\\
Oxford, UK\\
david.parker@cs.ox.ac.uk}}
\maketitle
\begin{abstract}
In concurrent stochastic games (CSGs), the number of joint actions that need to be
constructed can be exponential in the number of players. This can make the
verification of a model computationally expensive even in the case where it has
relatively few states. In this paper we focus on the cases where some of the players
are symmetric, and show how to construct representative joint actions directly,
without enumerating all their permutations. We refer to this construction as
action orbit reduction, which we further enhance with counter abstraction for
the case in which the players have local variables.
Furthermore, when the players update their local variables independently, under
certain assumptions we can compute the transition probabilities directly using
successor aggregation, without generating every combination of outcomes. We provide conditions under which the reduced game has the
same value as the original one for the zero-sum reachability and reward queries
considered. We have implemented the techniques in PRISM-games, with
syntactic checks for common violations of our assumptions. Finally, we evaluate
our techniques on a range of CSG benchmarks. For example, adding action orbit
reduction to the other two techniques reduces the total model construction and
model checking time on binary consensus with 12 symmetric players by a factor of
25.5. With a 1\,GB Java heap, the combined techniques reduce this time by up to
$108.9\times$ compared to the case without symmetry reduction.
\end{abstract}
\section{Introduction}\label{sec:intro}
Concurrent stochastic games (CSGs)~\cite{shapley1953sgs,alfaro2007concreachgames,dp2021cssystems} are a natural modelling choice for systems in which the participating agents/players
operate concurrently under uncertainty. Examples include, but are not
limited to, multi-agent systems such as patrol drones, autonomous vehicles,
distributed protocols and sensor networks~\cite{kwiatkowska2022pmcautonomy,dp2021cssystems}. In such settings, all
players choose their actions simultaneously at each step. The uncertainty in the model
dynamics stems from the fact that the resulting joint action profile (i.e.\ a tuple containing one action per player) induces a probability
distribution over the successor states. CSGs are a generalisation of
both turn-based stochastic games and concurrent games.

We focus on zero-sum queries, where the question we wish to answer is whether a given coalition of players can guarantee a desired objective, regardless of the other players' strategies.
For instance, in a patrol game the goal of the defenders is to
maximise the probability of detecting an intruder, while the intruder's goal is to minimise this probability.
We consider finite- and infinite-horizon properties over
both reachability probabilities and expected rewards.

Queries such as the above can be formulated in the temporal logic
rPATL~\cite{dp2012competitive,dp2021cssystems} and verified using probabilistic model checkers such as
PRISM-games~\cite{dp2020prismgames}.
However, as the number of players increases, verification can become
computationally expensive, even when the model has relatively few states.
More precisely, with $k$~players the following three sources of exponential growth arise:
(i)~the number of joint actions, since each of the $k$ players chooses one of $m$ actions, resulting in $m^k$ possible combinations;
(ii)~the number of states, especially when each of the $k$ players has its own local variable with $l$ possible values, resulting in $l^k$ possible combinations; and
(iii)~the successor outcomes induced by independent probabilistic updates, which can produce up to $d^k$  transitions, given $d$ possible outcomes for each player.

\emph{Symmetry reduction} is a well-established technique for mitigating state space
explosion in model checking by exploiting interchangeable components and verifying
properties on a smaller quotient model~\cite{clarke1996symmetry,emerson1996symmetry,norris1993symmetry}.
It has also been extended to probabilistic models such as Markov chains and
Markov decision processes (MDPs)~\cite{dp2006symmetry,donaldson2006symmetry,donaldson2009symmetry}
and to model checking for (non-probabilistic, turn-based) games~\cite{markey2014symmetry}.
However, to the best of our knowledge, no prior work applies symmetry reduction to the model checking of CSGs.
Crucially, symmetry reduction for Markov chains, MDPs and turn-based games
primarily targets the state space; the joint action explosion
which we tackle here has no direct counterpart in these models.

\medskip\noindent\textbf{Our contribution.}
We present a formal symmetry reduction framework for CSGs
which aims to mitigate all three sources of combinatorial explosion identified above.
Our main contribution is \emph{action orbit reduction} (AO;
Sections~\ref{sec:typing-groups} and~\ref{sec:soundness}), which extends symmetry reduction from quotienting the state space to joint action profiles in CSGs. More precisely, we focus on the case where swapping the actions of symmetric players does not change the transition probabilities and rewards, and show that joint actions that differ only by such a swap yield identical rows or columns of the payoff matrix solved at each state.
Therefore, the row or column is determined by how many players choose each kind
of action, which we refer to as an \emph{action type}.
As a result, when all $k$ symmetric players have the same $m$ action types available, the $m^k$ rows or columns of the original payoff matrix can be compressed to $\binom{m+k-1}{k}$, which grows polynomially in $k$ for a fixed $m$, instead of exponentially.
In combinatorial terminology, the vectors that contain these numbers are the weak compositions of $k$ into $m$ parts~\cite{stanley2011comb}.

\begin{figure*}[!t]
\centering
\begin{tikzpicture}[
  >={Stealth[length=2.2mm,width=1.6mm]},
  defender/.style={circle, draw=cBlockLine, fill=cBlockFill, inner sep=1.5pt,
                   minimum size=20pt, font=\small\color{cBlockLine}},
  intruder/.style={circle, draw=red!60, fill=red!11, inner sep=1.5pt,
                   minimum size=20pt, font=\small\color{red!70}},
  gridlabel/.style={font=\footnotesize\bfseries, text=black!50},
  row/.style={font=\scriptsize, inner sep=0pt, anchor=center},
  every node/.append style={font=\small}
]

\begin{scope}[local bounding box=parta]

  \fill[black!4] (0,1.5)   rectangle (1.5,3);   \fill[red!7]   (1.5,1.5) rectangle (3,3);     \fill[black!7] (0,0)     rectangle (1.5,1.5); \fill[black!4] (1.5,0)   rectangle (3,1.5);

  \draw[cBlockLine!45, dashed, thick, fill=cBlockFill!80] (2.1,1.95) circle (0.45);
  \draw[cBlockLine!45, dashed, thick, fill=cBlockFill!80] (0.75,0.95) circle (0.36);

  \draw[thick] (0,0) rectangle (3,3);
  \draw[thick, black!40] (1.5,0) -- (1.5,3);
  \draw[thick, black!40] (0,1.5) -- (3,1.5);

  \node[gridlabel] at (0.75,2.65) {NW};
  \node[gridlabel] at (2.25,2.65) {NE};
  \node[gridlabel] at (0.75,0.32) {SW};
  \node[gridlabel] at (2.25,0.32) {SE};

  \node[intruder] (intruder) at (2.25,2.0) {\faUserSecret};

  \node[defender] (d3) at (-0.6,0.55)  {\faUserShield};
  \node[defender] (d1) at (-0.6,2.75)  {\faUserShield};
  \node[defender] (d2) at (-0.6,1.65)  {\faUserShield};

  \node[font=\scriptsize\bfseries, text=cBlockLine] at (-0.6,0.05)  {$d_3$};
  \node[font=\scriptsize\bfseries, text=cBlockLine] at (-0.6,2.25)  {$d_1$};
  \node[font=\scriptsize\bfseries, text=cBlockLine] at (-0.6,1.15)  {$d_2$};

  \draw[->,thick,cBlockLine!85] (d1) -- (1.80,2.1);
  \draw[->,thick,cBlockLine!85] (d2) -- (1.80,1.8);
  \draw[->,thick,cBlockLine!85] (d3) -- (0.50,0.88);
\end{scope}

\node[font=\footnotesize, anchor=north] at ($(parta.south)!0.5!(parta.south)+(0,-0.62)$)
  {(a) Joint action \texttt{(scan\_NE,scan\_NE,scan\_SW)}};

\begin{scope}[xshift=5.5cm, local bounding box=partb]
  \draw[draw=cBlockLine, line width=0.8pt, rounded corners=3pt, fill=cBlockFill!55] (0,0) rectangle (4.2,3);
  \node[font=\footnotesize\bfseries, text=cBlockLine, anchor=south] at (2.1,3.02) {Full};
  \fill[cActiveFill] (0.07,2.17) rectangle (4.13,2.49);
  \fill[cActiveFill] (0.07,1.82) rectangle (4.13,2.14);
  \node[row] at (2.1,2.68) {\texttt{(scan\_NW,scan\_NW,scan\_NW)}};
  \node[row] at (2.1,2.33) {\texttt{(scan\_NE,scan\_NE,scan\_SW)}};
  \node[row] at (2.1,1.98) {\texttt{(scan\_NE,scan\_SW,scan\_NE)}};
  \foreach \dy in {-0.09,0,0.09} \fill (2.1,1.49+\dy) circle (0.55pt);
  \node[row] at (2.1,1.00) {\texttt{(scan\_SE,scan\_SE,scan\_SW)}};
  \node[row] at (2.1,0.65) {\texttt{(scan\_SE,scan\_SW,scan\_SE)}};
  \node[row] at (2.1,0.30) {\texttt{(scan\_SE,scan\_SE,scan\_SE)}};
  \node[font=\footnotesize, text=cBlockLine, anchor=north] at (2.1,-0.06) {$4^3=64$ rows};

  \draw[draw=cStopLine, line width=0.8pt, rounded corners=3pt, fill=cStopFill!55] (7.1,0) rectangle (8.9,3);
  \node[font=\footnotesize\bfseries, text=cStopLine, anchor=south] at (8.0,3.02) {Reduced};
  \fill[cActiveFill] (7.17,1.49) rectangle (8.83,1.81);
  \node[row] at (8.0,2.68) {$(3,0,0,0)$};
  \node[row] at (8.0,2.33) {$(2,1,0,0)$};
  \foreach \dy in {-0.09,0,0.09} \fill (8.0,2.03+\dy) circle (0.55pt);
  \node[row] at (8.0,1.65) {$(0,2,1,0)$};
  \foreach \dy in {-0.09,0,0.09} \fill (8.0,1.15+\dy) circle (0.55pt);
  \node[row] at (8.0,0.65) {$(0,0,1,2)$};
  \node[row] at (8.0,0.30) {$(0,0,0,3)$};
  \node[font=\footnotesize, text=cStopLine, anchor=north] at (8.0,-0.06) {$\binom{6}{3}=20$ rows};

  \draw[->, thick, cActiveLine] (4.13,2.33) to[out=0, in=180] (7.08,1.70);
  \draw[->, thick, cActiveLine] (4.13,1.98) to[out=0, in=180] (7.08,1.60);
  \node[font=\scriptsize, align=center, text=black!80] at (5.65,2.62) {action orbit\\reduction};
\end{scope}

\node[font=\footnotesize, anchor=north] at ($(partb.south)!0.5!(partb.south)+(0,-0.05)$)
  {(b) $64$ rows $\to$ $20$ orbit representatives};

\end{tikzpicture}
\caption{The patrol game with three defenders (see Section~\ref{sec:example}).}\label{fig:patrol}
\end{figure*}

In our explicit-state implementation, this reduces the computational cost of both phases of verification:
(i) the construction phase, by generating one representative joint action for each of these vectors directly, instead of enumerating all joint actions of the symmetric players at each reachable state; and
(ii) the model checking phase, by shrinking the matrix games solved during value iteration.

Furthermore, in order to handle models where
symmetric players have their own local variables, we complement action orbit reduction
with two further techniques: (i) \emph{counter abstraction} (CA;
Section~\ref{sec:counter-abs}); and (ii) \emph{successor aggregation} (SA;
Section~\ref{sec:tool-support}). The former maps symmetric configurations of the players' local states to representative
states~\cite{donaldson2006symmetry,emerson1999reduction}. The reason this is needed is that, when the players update their own local variables, swapping their actions changes which player ends up in each local state. Thus, the two joint actions induce different distributions over the states of the original game, even though they can result in the same distribution over representative states
(Section~\ref{sec:ao-on-quotient}). Successor aggregation computes these
probabilities by considering how many players are in each local state after
the update, without enumerating concrete outcomes.

We show that, under the symmetry
conditions of Section~\ref{sec:orbit-reduction}, every finite-horizon
zero-sum query of the rPATL fragment we consider has the same value in the reduced CSG as in the original one. The same also applies to
unbounded reachability probabilities and, under an additional positivity assumption,
to unbounded expected reachability rewards.
We have implemented the framework inside PRISM-games and complemented it with
automatic syntactic checks (Section~\ref{sec:tool-support}), which detect common
violations of these conditions.
We evaluate our approach on a variety of CSG benchmarks, where we show that adding action orbit reduction reduces the total model construction and model checking time and allows larger model instances to be verified.
For example, adding AO to CA and SA reduces this time on the binary consensus game with 12 symmetric players by a factor of 25.5.
Moreover, under the same time and memory limits, the implementation without symmetry reduction either runs out of memory or times out on instances of this game with 9 or more symmetric players. On the other hand, our approach constructs and checks an instance with 20 symmetric players in less than one second.
\space
\section{Preliminaries}\label{sec:prelim}

We begin with some background on CSG model checking, using the definitions of CSGs and reward structures from~\cite{knps2018qest}.
$\mathrm{Dist}(X)$ denotes the set of probability distributions over a finite
set~$X$. For a finite set $X$, we write $\Pi_X$ for the group of all
permutations of~$X$, i.e.\ of all bijections $\pi : X \to X$.
We also use these permutations for joint action profiles and tuples of local
states. We explain how this is done in Definition~\ref{def:localgroup} and
Section~\ref{sec:counter-abs}.

\smallskip\noindent\textbf{Matrix games.}
A two-player zero-sum \emph{matrix game} is given by a real-valued payoff
matrix~$Z$. Its minimax value $\mathrm{val}(Z) = \max_{p}\min_{q}\, p^\top Z q$ is
computed via linear programming~\cite{vonstengel2024zerosumlp},
where $p$ and $q$ are mixed strategies of the row and column player, respectively, i.e.\ distributions over the rows and columns of~$Z$.

\smallskip\noindent\textbf{Concurrent stochastic games.}
A \emph{concurrent stochastic game} (CSG) is a tuple $\mathcal{G}=(N,S,\bar{s},A,\Delta,\delta,AP,L)$ where $N=\{1,\dots,n\}$ is a finite set of players; $S$ is a finite set of states and $\bar{s}\in S$ is an initial state; $A=(A_1\cup\{\perp\})\times\cdots\times(A_n\cup\{\perp\})$ where each $A_i$ is a finite set of actions available to player $i\in N$ and $\perp$ is an idle action disjoint from $\bigcup_{i\in N}A_i$.
We assume that the player action sets $A_i$ are pairwise disjoint.
$\Delta:S\to 2^{\cup_{i\in N}A_i}$ is a function which specifies the available actions in each state; $\delta:S\times A\to \mathrm{Dist}(S)$ is a probabilistic transition function; $AP$ is a set of atomic propositions and $L:S\to 2^{AP}$ is a labelling function.

In state~$s$, each player $i\in N$ chooses an action from $A_i(s)$, where $A_i(s)=\Delta(s)\cap A_i$ if this set is non-empty and $A_i(s)=\{\perp\}$ otherwise.
If the players select an enabled \emph{joint action profile} $\mathbf{a}=(a_1,\dots,a_n)\in A_1(s)\times\cdots\times A_n(s)$, then the next state is sampled from $\delta(s,\mathbf{a})$.
A \emph{reward structure} is a pair $r=(r_A,r_S)$ where $r_A:S\times A\to\mathbb{R}$ and $r_S:S\to\mathbb{R}$
assign action and state rewards, respectively. We write $A(s)=\prod_{i\in N} A_i(s)$ for the set of enabled joint actions in state~$s$,
and, for any set of players $X \subseteq N$, we write
$A_X(s)=\prod_{i\in X} A_i(s)$ for the enabled joint actions of the players in $X$ at state~$s$.

\smallskip\noindent\textbf{rPATL and value iteration.}
For CSGs, properties of the model are specified using the temporal logic
rPATL~\cite{dp2012competitive,dp2021cssystems}. A typical property is
$\Phi = \langle\!\langle C \rangle\!\rangle\, \mathrm{P}_{\geq p}[\mathrm{F}\, \mathit{goal}]$,
which means that the players in coalition $C$ have strategies which ensure that states
labelled $\mathit{goal}$ are reached with probability at least $p$, irrespective
of the strategies chosen by the other players $\bar{C}=N\setminus C$.
In this paper, we consider zero-sum queries of the form:
\[
\begin{aligned}
\Phi &\;::=\; \langle\!\langle C \rangle\!\rangle\, \mathrm{P}_{\bowtie p}[\psi]
\;\mid\; \langle\!\langle C \rangle\!\rangle\, \mathrm{R}^{r}_{\bowtie x}[\rho],\\
\psi &\;::=\; \mathrm{F}\, a \;\mid\; \mathrm{F}^{\le h}\, a,
\qquad \rho \;::=\; \mathrm{C}^{\le h} \;\mid\; \mathrm{F}\, a,
\end{aligned}
\]
where $C \subseteq N$ is a coalition, $\bowtie\,\in \{<,\le,\ge,>\}$,
$p \in [0,1]$ is a probability bound, $x \in \mathbb{Q}$ is a reward
bound, $r$ is a reward structure, $h \in \mathbb{N}$ is a step bound, and $a$
is a Boolean combination of atomic propositions.
The property $\mathrm{F}\,a$ means that a state satisfying $a$ is eventually
reached. For $\mathrm{F}^{\le h}\,a$, this must happen within $h$ steps.
Moreover, $\mathrm{C}^{\le h}$ denotes the reward accumulated over the first $h$
steps, and $\mathrm{R}^r[\mathrm{F}\,a]$ the expected reward accumulated
until a state satisfying $a$ is reached.
In addition, numerical queries $\mathrm{P}_{\min=?}$, $\mathrm{P}_{\max=?}$,
$\mathrm{R}^r_{\min=?}$ and $\mathrm{R}^r_{\max=?}$ return the value
instead of comparing it to a bound.
For reachability queries, $T=\{s\in S\mid s\models a\}$ is the target set.
The semantics follows~\cite{dp2021cssystems}.

To check these properties, we solve a CSG with two players.
The first player chooses a joint action for $C$ and the second chooses a
joint action for $\bar{C}$~\cite{dp2021cssystems}.
We assume that $C$ acts as the maximiser and $\bar{C}$ as the minimiser.
Value iteration starts from initial values $v^{(0)}(s)$, which for reachability
probabilities are equal to~$1$ at target states and~$0$ elsewhere, while for
reward queries they are set to~$0$ in every state.
For reachability queries, the values of target states remain fixed in all
iterations. To update each remaining state~$s$ in iteration $t\geq1$, we
construct a payoff matrix $Z_s^{(t)}$, whose rows correspond to the joint
actions in $A_C(s)$ and whose columns correspond to those in $A_{\bar C}(s)$.
For reward queries, its entries are given by
$Z_s^{(t)}(\mathbf{a}_C,\mathbf{a}_{\bar{C}}) = r_S(s) + r_A(s,\mathbf{a}) + \sum_{s'}\delta(s,\mathbf{a})(s')\cdot v^{(t-1)}(s')$,
where $\mathbf{a} = (\mathbf{a}_C, \mathbf{a}_{\bar{C}})$, and for probability
queries the reward terms are omitted.
Solving this matrix game gives $v^{(t)}(s)=\mathrm{val}(Z_s^{(t)})$.
We use $\mathrm{val}(\mathcal{G}, C,
\Phi)$ to denote the value of query~$\Phi$ in CSG~$\mathcal{G}$.
\space
\section{Motivating Example}\label{sec:example}

As a simple example, we can consider the game in Figure~\ref{fig:patrol}a, where
three defenders $d_1$, $d_2$ and $d_3$ (forming the coalition~$C$) try to detect an
intruder (the adversary~$\bar{C}$) in a facility that is separated into four
quadrants $\mathit{NW}$, $\mathit{NE}$, $\mathit{SW}$ and $\mathit{SE}$. We use this
\emph{patrol game with three defenders} throughout the paper in order to explain how
the definitions and reductions apply to a concrete game. The \emph{global} state of
this game can be described as a pair that contains the current quadrant of the
intruder and whether it has been detected. In Figure~\ref{fig:patrol}a, for instance, where the intruder is in $\mathit{NE}$
and has not been detected, the state is $(\mathit{NE},\,\mathit{false})$. Also, note
that the defenders have no \emph{local} state of their own here (we add defender
positions later in Section~\ref{sec:counter-abs}).

The game proceeds as follows: in a single time step, the intruder either stays in
its current quadrant or moves to an adjacent one, while at the same time each
defender chooses one of the four scan actions (\texttt{scan\_NW},
\texttt{scan\_NE}, \texttt{scan\_SW} or \texttt{scan\_SE}). Whenever a defender
scans the quadrant to which the intruder has moved, it detects the intruder with
probability~$p$, independently of the other defenders. Also, the detection
probability~$p$ is assumed to be the same for all defenders. This setup can be
thought of as a simple pursuit-evasion game on a grid
topology~\cite{chung2011survey}. We are interested in computing the rPATL query
$\langle\!\langle C \rangle\!\rangle\, \mathrm{P}_{\max=?}[\mathrm{F}^{\le h}\, \mathit{detected}]$,
which represents the maximum probability of the intruder being detected
within~$h$ time steps, irrespective of how it moves.

It is worth noting, however, that even in this small three-defender game, the
coalition already has $4^3 = 64$ joint actions per state. If we compare the
coalition joint action $\mathbf{a}_C = \texttt{(scan\_NE, scan\_NE, scan\_SW)}$,
where $d_1$ and $d_2$ choose \texttt{scan\_NE} while $d_3$ chooses
\texttt{scan\_SW}, with $\mathbf{a}'_C = \texttt{(scan\_NE, scan\_SW, scan\_NE)}$,
where $d_2$ and $d_3$ swap their choices, two defenders still scan $\mathit{NE}$
and one scans $\mathit{SW}$. Because~$p$ is the same for all defenders, the
intruder has the same probability of being detected under either joint action,
irrespective of where it moves. Also, recall that the state only contains the
current quadrant of the intruder and whether it has been detected. As a result,
$\mathbf{a}_C$ and $\mathbf{a}'_C$ produce the same transition probabilities as
well.

In order to avoid keeping such joint actions separately, we represent them by a
\emph{vector of action counts}, which essentially is a tuple of how many
defenders choose each scan action. For $\mathbf{a}_C$ and $\mathbf{a}'_C$, this
vector is $\mathbf{c}=(0,2,1,0)$ (for \texttt{scan\_NW}, \texttt{scan\_NE},
\texttt{scan\_SW} and \texttt{scan\_SE}, respectively). When there are $k$
defenders with $m$ scan actions each, the number of these vectors is
$\binom{m+k-1}{k}$, rather than $m^k$ joint actions. In our example, where
$k=3$ and $m=4$, keeping one representative joint action for each vector
under \emph{action orbit reduction} results in a payoff matrix with
$\binom{6}{3}=20$ rows instead of~64, i.e.\ a reduction by a factor of~3.2
(Figure~\ref{fig:patrol}b).
\space
\section{Action Orbit Reduction}\label{sec:orbit-reduction}

We now formalise the symmetry reduction approach outlined above.
In classical symmetry reduction~\cite{clarke1996symmetry,emerson1996symmetry,dp2006symmetry,donaldson2006symmetry}, orbits are equivalence classes of states, which we call \emph{state orbits} (see also Section~\ref{sec:counter-abs}). Here, we extend this idea by treating orbits as equivalence classes of joint action profiles, which we denote as \emph{action orbits}.

\subsection{Action Orbits and Symmetric Player Sets}\label{sec:typing-groups}

In order to reduce the number of joint actions, we must first identify the concrete actions of
different players that we should treat as instances of the same abstract choice.
We call such an abstract choice an \emph{action type} because it captures which choice is made, and not which player makes it.
We define this formally using the concept of an action type map below.

  \begin{defn}[Action type map]\label{def:typing}
An \emph{action type map} for a set of players $H \subseteq N$ is a surjection
 $\tau : \bigcup_{i \in H} A_i \to \Theta$ onto a finite set~$\Theta$ of
 action types. We say that, for $i,j\in H$, actions
 $a \in A_i$ and $b \in A_j$ have the same action type iff
 $\tau(a)=\tau(b)$.
\end{defn}

In the patrol game, $\Theta$ consists of \texttt{scan\_NW}, \texttt{scan\_NE},
\texttt{scan\_SW} and \texttt{scan\_SE}, and $\tau$ maps each defender's scan
action to the corresponding type (for instance, each defender's action that
scans $\mathit{NW}$ is mapped to \texttt{scan\_NW}). Note that in a joint action
profile we write each defender's action using its type, since its position in
the tuple already shows which defender chooses it.

For each set of players $H$ to which we apply the reduction, we require that:
(i) all players in $H$ have the same set of action types; and
(ii) in every reachable state $s$, each player in $H$ has at most one enabled
action of any given type. Since different players have disjoint action sets (Section~\ref{sec:prelim}),
when a permutation maps player~$i$ to another player~$j$, we must replace
a non-idle action $a \in A_i(s)$ by an enabled action $b \in A_j(s)$ of the same
type, i.e.\ $\tau(b)=\tau(a)$. If player~$j$ has an enabled action of this type
at~$s$, condition~(ii) ensures that this action~$b$ is unique.
Furthermore, when a player can only choose the idle action, we extend $\tau$ by setting
$\tau(\perp) = \theta_\perp$, where $\theta_\perp \notin \Theta$ is a special label for the idle action.

We refer to the members of $H$ as \emph{orbit players}.
In Section~\ref{sec:intro} we considered the case where these players are
symmetric, and we give the conditions under which $H$ is a symmetric player set
in Definition~\ref{def:symset}.
First, to determine which players in $H$ can be permuted at a given state~$s$,
we need to consider which action types are enabled for each of them at~$s$. The
reason is that, even though all players in $H$ have the same set of action types, at
a particular state~$s$ different players may have different subsets of action types
enabled. In this case, if we permute them, we could obtain a joint action that is
not enabled at~$s$. To avoid this, we partition~$H$ into groups of players with the
same enabled action types at~$s$ and only permute players within each group.

\begin{defn}[Player partition at a state]\label{def:localgroup}
Consider a reachable state $s$ and a non-empty set of players $H \subseteq N$
with action type map~$\tau$. For a player $p \in H$, the \emph{enabled action
types} of $p$ at $s$ are the types $\tau(a)$ of its enabled actions
$a \in A_p(s)$. A \emph{player partition} of $H$ at $s$ is a partition into
\emph{player groups} $H_1(s),\ldots,H_g(s)$ such that players in the same player
group have the same enabled action types at~$s$. Unless stated otherwise, we take the coarsest such
partition, whose player groups are precisely the classes of players with the
same enabled action types. We write $K_H(s)$ for the set of all permutations
of $H$ that map each player to a player in the same player group.

For $\pi \in K_H(s)$ and $\mathbf{a} \in A(s)$, we use
$\pi_s(\mathbf{a})$ to denote the joint action profile that is obtained when
the players in $H$ are permuted according to $\pi$. In particular, if player
$p$ chooses action $a_p$, then player $\pi(p)$ is assigned its unique enabled
action of the same type as $a_p$, while the actions of players outside $H$
remain unchanged. This profile is well defined because $\pi$ only permutes
players that have the same enabled action types and each player has at most one
enabled action of each type at~$s$. For $\mathbf{a}_H\in A_H(s)$, we also use
$\pi_s(\mathbf{a}_H)$ for the corresponding profile when only the players in
$H$ are considered.
\end{defn}

For instance, consider a variant of the patrol game with a state $s$ at which defenders $d_1$ and $d_2$ have
all four scan actions enabled, while $d_3$ is not allowed to choose a scan action in this state
and therefore can only choose the idle action~$\perp$. Then $d_1$ and $d_2$ have all four action types in~$\Theta$ enabled, while the
only enabled action type of $d_3$ is~$\theta_\perp$. This results in the player groups $H_1(s)=\{d_1,d_2\}$ and $H_2(s)=\{d_3\}$,
which means that $K_H(s)$ consists of the identity permutation and the
permutation $\pi$ which swaps $d_1$ and $d_2$ and leaves $d_3$ unchanged. For
the enabled profile $\mathbf{a}_H=(\texttt{scan\_NE},\texttt{scan\_SW},\perp)$,
we then obtain $\pi_s(\mathbf{a}_H)=(\texttt{scan\_SW},\texttt{scan\_NE},\perp)$.

We can now define action orbits. At a reachable state $s$, two
enabled profiles $\mathbf{a}_H,\mathbf{b}_H \in A_H(s)$ belong to the same
\emph{action orbit} iff $\mathbf{b}_H=\pi_s(\mathbf{a}_H)$ for some
$\pi \in K_H(s)$. For a single player group $H_j(s)$, the same
definition applies with $\Pi_{H_j(s)}$ instead of $K_H(s)$.

We define action orbits using only the enabled action types, so joint actions in the same
action orbit can still have different transition probabilities or rewards. For example, if $d_1$ could detect the intruder with a
higher probability than $d_2$, then $(\texttt{scan\_NE},\texttt{scan\_SW},\perp)$ and
$(\texttt{scan\_SW},\texttt{scan\_NE},\perp)$ would be in the same action orbit, even though
they would give different detection probabilities when the intruder moves
to $\mathit{NE}$. Thus, in order to keep only one joint action from each action
orbit (Section~\ref{sec:soundness}), we require that all joint actions in the same
action orbit give the same transition probabilities and have the same rewards
(for any fixed actions of the players outside~$H$),
and that all players in $H$ belong to the same side of the coalition partition.

\begin{defn}[Symmetric player set]\label{def:symset}
Suppose $H \subseteq N$ is a set of players and $\tau$ is an action type map for~$H$.
We say that $H$ is a \emph{symmetric player set} with respect to a coalition $C$ and query $\Phi$ if the following hold:
\begin{enumerate}
\item[(O1)] \emph{Transition invariance:} for every reachable state $s$, enabled joint action profile $\mathbf{a} \in A(s)$ and $\pi \in K_H(s)$, one has $\delta(s,\pi_s(\mathbf{a})) = \delta(s,\mathbf{a})$.
\item[(O2)] \emph{Reward invariance:} for every reward structure $r = (r_A, r_S)$ used in $\Phi$, every reachable state $s$, every
enabled joint action profile $\mathbf{a} \in A(s)$, and every $\pi \in K_H(s)$, one has $r_A(s,\pi_s(\mathbf{a})) = r_A(s,\mathbf{a})$.
\item[(O3)] \emph{Coalition compatibility:} all players in $H$ belong to the same side of the coalition partition, i.e.\ either $H \subseteq C$ or $H \subseteq \bar{C}$.
\end{enumerate}
\end{defn}

For the patrol game of Section~\ref{sec:example}, the transition probabilities
at each state depend only on the number of defenders that scan each quadrant,
which stays the same when we permute their actions, so~(O1) holds. Furthermore, the detection query does not use rewards, so
(O2) holds as well. Finally, the defenders form the coalition and the
intruder is the only adversary, which means that (O3) also holds.

In our work, the action type map and the set $H$ are given as
inputs to the reduction.

\subsection{Soundness of Action Orbit Reduction}\label{sec:soundness}
Once the action orbits are defined, we can reduce the number of joint
actions used during value iteration. At each reachable state, we choose one
joint action of the players in $H$ from each action orbit, which we call the
representative of that action orbit. We show that, under the symmetry assumptions, keeping only these
representatives does not change the value computed by value iteration. To see this, consider the
patrol game of Section~\ref{sec:example}, where the joint actions $\mathbf{a}_C = \texttt{(scan\_NE, scan\_NE, scan\_SW)}$ and
$\mathbf{a}'_C = \texttt{(scan\_NE, scan\_SW, scan\_NE)}$ have the same detection probabilities, and as a result they produce the
same row of the payoff matrix. In
general, two joint actions that are in the same orbit produce the same row of a payoff
matrix when the players in $H$ are on the coalition side, and the same
column when they are on the adversary side. For each matrix game solved during
value iteration, the reduction removes such duplicates, which does not change
its minimax value.
For each player group $H_j(s)$, we can choose one representative from each orbit of its
joint actions, since $K_H(s)$ only permutes players within the same player group. We
then obtain the joint action representatives for $H$ by combining one
representative from each player group in every possible way.
In the example after Definition~\ref{def:localgroup}, the player group
$\{d_1,d_2\}$ contributes $\binom{5}{2}=10$ representatives, one for each vector of action counts, and the singleton player group $\{d_3\}$ contributes one, which means that
we keep $10$ joint actions for $H$ instead of $4 \times 4 = 16$.
If we use only these representatives for~$H$, along with the enabled actions of
the players outside~$H$, we get a reduced two-player CSG between $C$ and
$\bar C$ (as in Section~\ref{sec:prelim}).
At each reachable state~$s$ and iteration~$t$, we write $\hat Z_s^{(t)}$ for its payoff matrix, where $C$ and $\bar C$ randomise over the rows and columns of $\hat Z_s^{(t)}$, respectively.

\begin{thm}[Soundness of action orbit reduction]\label{thm:soundness}
Assume that $H$ is a symmetric player set with respect to coalition $C$ and
query $\Phi$ as in Definition~\ref{def:symset}. Then, for every iteration
$t\geq1$ and every reachable state~$s$ at which value iteration solves a
matrix game, the reduced and original matrix games have the same value,
i.e.\ $\mathrm{val}(\hat Z_s^{(t)})=\mathrm{val}(Z_s^{(t)})$.
Hence the original and reduced value iterates agree at every reachable state.
\end{thm}

Note that the proof of Theorem~\ref{thm:soundness}, which is given in
Appendix~\ref{app:soundness-proof}, still holds if we divide the player groups
from Definition~\ref{def:localgroup} into smaller groups, as long as
conditions~\textup{(O1)}--\textup{(O3)} hold for the permutations that these
smaller groups allow. In Section~\ref{sec:ao-on-quotient}, we apply the theorem
to smaller groups in which the players also have the same local state.

\subsection{Local Variables and Counter Abstraction} \label{sec:counter-abs}
Next, we consider the case where the orbit players also have local variables,
which specify each player's local state, such as its position or a counter.
This is important because, in many CSG models, the number of states then grows
exponentially in the number of players.
In this case, even if the behaviour of two orbit players is identical,
permuting their actions can produce a different transition distribution when each
player updates its own local state. When this happens, the transition invariance
condition \textup{(O1)} of Definition~\ref{def:symset} is violated, so
Theorem~\ref{thm:soundness} cannot be applied.
We address this using \emph{counter abstraction}~\cite{pnueli2002counterabs}
(also known as \emph{generic representatives}~\cite{emerson1999reduction,emerson2003combining} in the symmetry reduction literature).
This stores only how many orbit players occupy each local state,
not which player is in a particular local state,
and has been applied to simpler probabilistic models such as Markov chains and MDPs~\cite{donaldson2006symmetry,donaldson2009symmetry}.

\begin{figure}[t]
  \centering
  \begin{tikzpicture}[
    >={Stealth[length=2.0mm,width=1.5mm]},
    cnode/.style={draw=cActiveLine, rounded corners=2pt, inner sep=3pt, font=\scriptsize,
                  fill=cActiveFill!75, minimum width=29mm, align=center},
    anode/.style={draw=cBlockLine, rounded corners=2pt, inner sep=3pt, font=\scriptsize,
                  fill=cBlockFill, minimum width=29mm, align=center},
    orbitbox/.style={draw=cCheckLine, dashed, rounded corners=4pt, inner sep=4pt, fill=cCheckFill!45},
    lab/.style={font=\scriptsize, text=black!70},
    every path/.append style={semithick},
  ]
    \node[cnode] (s1) at (0,0) {$s_1$:\; int${=}\mathit{NE}$,\; $l_1{=}\mathit{NW}$,\; $l_2{=}\mathit{SE}$};
    \node[cnode] (s2) at (0,-1.0) {$s_2$:\; int${=}\mathit{NE}$,\; $l_1{=}\mathit{SE}$,\; $l_2{=}\mathit{NW}$};
    \begin{pgfonlayer}{background}\node[orbitbox, fit=(s1)(s2), label={[lab]above:source orbit}] (sbox) {};\end{pgfonlayer}

    \node[cnode] (t1) at (4.55,0) {$s'_1$:\; int${=}\mathit{SE}$,\; $l_1{=}\mathit{NE}$,\; $l_2{=}\mathit{SE}$};
    \node[cnode] (t2) at (4.55,-1.0) {$s'_2$:\; int${=}\mathit{SE}$,\; $l_1{=}\mathit{SE}$,\; $l_2{=}\mathit{NE}$};
    \begin{pgfonlayer}{background}\node[orbitbox, fit=(t1)(t2), label={[lab]above:successor orbit}] (tbox) {};\end{pgfonlayer}

    \draw[<->, black!55] (s1.south) -- node[right, font=\scriptsize, inner sep=1.5pt] {$\pi$} (s2.north);
    \draw[<->, black!55] (t1.south) -- node[right, font=\scriptsize, inner sep=1.5pt] {$\pi$} (t2.north);

    \draw[->, cCheckLine] (s1.east) -- (t1.west);
    \draw[->, cCheckLine] (s2.east) -- (t2.west);

    \draw[dotted, gray!70] ($(sbox.west)+(0,-1.28)$) -- ($(tbox.east)+(0,-1.28)$);
    \node[lab, font=\scriptsize\itshape, anchor=south east, inner sep=1pt] at ($(tbox.east)+(0,-1.28)$) {concrete};
    \node[lab, font=\scriptsize\itshape, anchor=north east, inner sep=1pt] at ($(tbox.east)+(0,-1.28)$) {abstract};

    \node[anode] (srep) at (0,-2.55) {$\tilde{s}$:\; int${=}\mathit{NE}$,\; $\{\mathit{NW}{:}1,\,\mathit{SE}{:}1\}$};
    \node[anode] (trep) at (4.55,-2.55) {$\tilde{s}'$:\; int${=}\mathit{SE}$,\; $\{\mathit{NE}{:}1,\,\mathit{SE}{:}1\}$};

    \draw[->, thick] (sbox.south) -- node[right, font=\scriptsize, pos=0.74] {$\repf$} (srep.north);
    \draw[->, thick] (tbox.south) -- node[right, font=\scriptsize, pos=0.74] {$\repf$} (trep.north);

    \draw[->, very thick, cBlockLine] (srep.east) -- (trep.west);
  \end{tikzpicture}
  \caption{Counter abstraction (extended patrol game): two concrete transitions between states related by a permutation of the orbit players induce a single transition between representative states.}
  \label{fig:counterabs}
\end{figure}
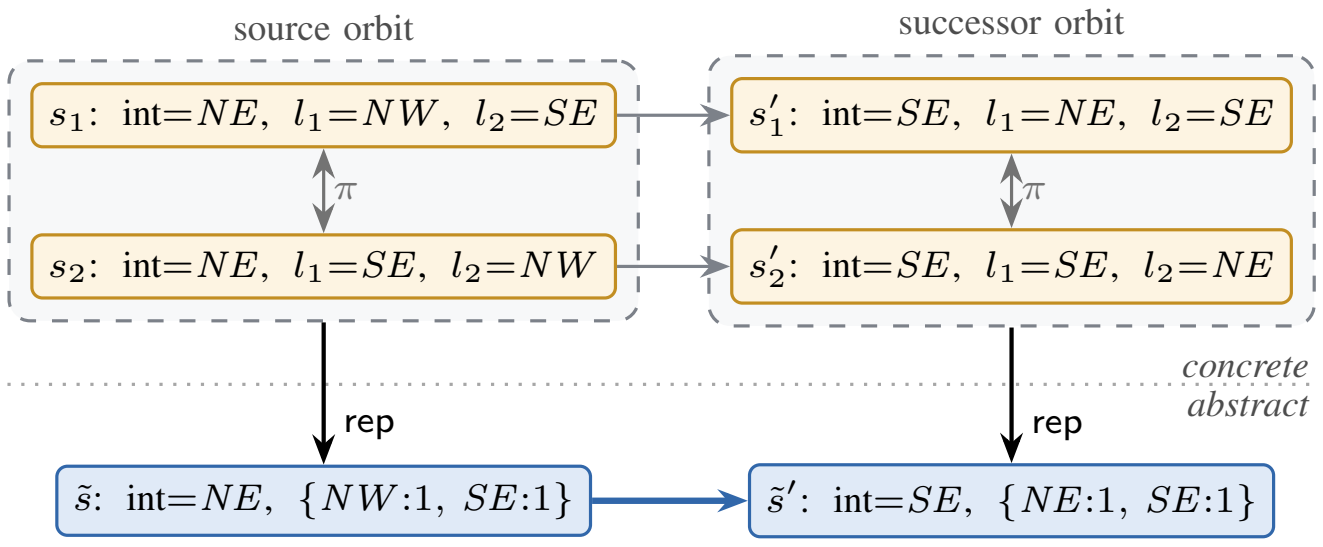

In order to apply counter abstraction, we first require the model to remain
symmetric when we permute the players' local states together with their
actions. To illustrate this, we consider a version of the patrol game with two
defenders and extend the model so that each defender $d_i$'s grid position
$l_i$ is part of the state. Suppose that at state~$s$ we have $l_1=\mathit{NW}$
and $l_2=\mathit{SE}$, and the defenders choose
$\mathbf{a}_H=(\texttt{scan\_NE},\texttt{scan\_SW})$. If $\pi$ is the
permutation that swaps $d_1$ and $d_2$, then $\pi(s)$ has $l_1=\mathit{SE}$ and
$l_2=\mathit{NW}$, and the swapped action profile is
$(\texttt{scan\_SW},\texttt{scan\_NE})$. For symmetry to hold, taking this
swapped profile from $\pi(s)$ must reach each swapped successor $\pi(s')$ (for
example, $l_1=\mathit{SE}, l_2=\mathit{NE}$ instead of
$l_1=\mathit{NE}, l_2=\mathit{SE}$; see Figure~\ref{fig:counterabs}) with the
same probability as $s'$ is reached from~$s$, and with the same state and
action rewards. As a result, swapping the defenders' positions and actions preserves the rewards and the probability of reaching each state orbit. For example, the probability that one defender ends up in $\mathit{NE}$ and the other in $\mathit{SE}$ stays the same. In general, a player may have several local
variables, so we collect their current values into a \emph{local state tuple},
with corresponding variables in the same order for all players in~$H$.

\begin{defn}[Symmetry under permutation of the players' local states]\label{def:equivariance}
\emergencystretch=1em
Let $H \subseteq N$ be a set of players with action type map~$\tau$.
A permutation $\pi \in \Pi_H$ acts on a state $s$ by permuting the
local state tuples of the orbit players, leaving all other state components unchanged. We write $\pi(s)$ for the resulting
state and assume that the state space is closed under these permutations.
We say that $H$ satisfies \emph{symmetry under permutation of the players' local states} with respect to
a query~$\Phi$ if the
following conditions hold for all states $s \in S$, all enabled joint actions
$\mathbf{a} \in A(s)$, and all $\pi \in \Pi_H$:
\begin{enumerate}
\item[(O1$'$)] \emph{Transition symmetry:}
each orbit player $\pi(p)$ has exactly one enabled action at $\pi(s)$ with
the same action type as the action chosen by $p$ at $s$. We denote the
resulting joint action by $\pi(\mathbf{a})$, in which the players outside~$H$ keep
their actions. This joint action belongs to $A(\pi(s))$, and
$\delta(\pi(s), \pi(\mathbf{a}))(\pi(s')) = \delta(s, \mathbf{a})(s')$
for all $s' \in S$.
\item[(O2$'$)] \emph{Reward symmetry:}
for every reward structure $r = (r_A,r_S)$ used in~$\Phi$, $r_A(\pi(s), \pi(\mathbf{a})) = r_A(s, \mathbf{a})$ and
$r_S(\pi(s)) = r_S(s)$.
\item[(O4)] \emph{Target symmetry:}
if $\Phi$ has a target set~$T$, then $\pi(s)\in T$ iff $s\in T$.
\end{enumerate}
\end{defn}

\smallskip\noindent\textbf{Construction of the quotient CSG.}
Let $H = \{p_1,\ldots,p_k\}$ be a set of players in which each player has a local state tuple.
Formally, the state orbit of a state $s$ under $\Pi_H$ is the set $\{\pi(s) : \pi \in \Pi_H\}$.
Moreover, we use the representative function $\repf(s)$ to denote the
unique representative of the state orbit of $s$, obtained by sorting the local state
tuples of the orbit players in lexicographic order~\cite{dp2006symmetry,donaldson2006exactapprox}.
The fact that a permutation only changes their order means that
$\repf(\pi(s)) = \repf(s)$ for all $\pi \in \Pi_H$. As a result, we use the
same representative for all states in an orbit.

The resulting quotient CSG $\tilde{\mathcal{G}}$ has state space
$\tilde{S} = \{\repf(s) : s \in S\}$ and initial state $\repf(\bar{s})$.
Since each quotient state $\tilde{s} \in \tilde{S}$ is itself a state of
$\mathcal{G}$, it has the same enabled actions, labels and rewards as in the
original game. Moreover, to compute its transition probabilities, we sum the
probabilities of the concrete successors mapped to the same representative, i.e.\
$\tilde{\delta}(\tilde{s}, \mathbf{a})(\tilde{s}') =
\sum_{\substack{s' \in S,\; \repf(s') = \tilde{s}'}} \delta(\tilde{s}, \mathbf{a})(s')$.
In Figure~\ref{fig:counterabs} we show this construction, where the two source
states are mapped to the representative state~$\tilde{s}$ and the two successor
states to~$\tilde{s}'$, resulting in a single transition from~$\tilde{s}$ to
$\tilde{s}'$ in the quotient CSG. Note that in the figure we show the local
states in~$\tilde{s}$ and~$\tilde{s}'$ as counts, since these counts uniquely
determine the sorted order.
Note that, for the quotient to give the same value for a coalition query, we also require that the
objective specified by~$\Phi$ is invariant under permutations of the orbit players. For reachability probability and expected reachability reward properties,
the states which belong to the same orbit must agree on whether the target has been reached, which is condition~(O4) of Definition~\ref{def:equivariance}. The corresponding reward symmetry is
required by condition~(O2$'$). For a query~$\Phi$, we write $v^{(t)}$ and
$\tilde{v}^{(t)}$ for the values computed at iteration~$t$ of value iteration
on $\mathcal{G}$ and $\tilde{\mathcal{G}}$, respectively.

\begin{thm}[Quotient soundness]\label{thm:quotient}
Suppose that $H$ satisfies Definition~\ref{def:equivariance} and condition~\textup{(O3)}
of Definition~\ref{def:symset} with respect to coalition~$C$ and query~$\Phi$.
Then $\tilde{v}^{(t)}(\repf(s)) = v^{(t)}(s)$ for all $t \ge 0$ and $s \in S$.
In particular, if $\Phi$ is a finite-horizon query, then
$\mathrm{val}(\tilde{\mathcal{G}}, C, \Phi)=\mathrm{val}(\mathcal{G}, C, \Phi)$.
\end{thm}

\begin{IEEEproof}[Proof sketch]
We prove the claim by induction on~$t$. For $t=0$, the initial values for
reachability probabilities agree because of condition~(O4), while for reward
queries all initial values are~$0$. Furthermore, the target values of reachability queries remain fixed and
equal at every iteration. Assume that the claim holds at iteration $t-1$, and let $\tilde{s}=\repf(s)$.
At~$\tilde{s}$, the original and quotient games have the same joint actions and
rewards, and they also have the same entries of the payoff matrix; this stems from the
fact that $\tilde{\delta}$ adds together the probabilities of concrete
successors with the same representative~$\tilde{s}'$, all of which agree with
$\tilde{v}^{(t-1)}(\tilde{s}')$ by the induction hypothesis.

It remains to compare the original payoff matrices at~$s$ and~$\tilde{s}$.
If we pick a permutation $\pi \in \Pi_H$ with $\pi(s) = \tilde{s}$, then~(O1$'$)
matches each enabled joint action at~$s$ with a unique one at~$\tilde{s}$ and
preserves the probability of each corresponding successor $\pi(s')$. Since their
values at iteration $t-1$ agree by induction and the rewards are equal by~(O2$'$)
for reward queries, the fact that all orbit players are on the same side of the
coalition partition (by~(O3)) means that the two matrices differ only in the
order of their rows or columns. For this reason, the minimax value
remains unchanged, and the induction step follows. The full proof is given in
Appendix~\ref{app:quotient-proof}.
\end{IEEEproof}

We now consider the unbounded cases. Note that, unlike in the finite-horizon setting, the value in the expected
reachability reward case may be infinite.

\begin{cor}[Unbounded reachability probabilities and rewards]\label{cor:quotient-unbounded}
Let $\Phi_\infty$ denote either an unbounded reachability probability
query or an expected reachability reward query for coalition~$C$. Suppose that the assumptions
of Theorem~\ref{thm:quotient} hold for~$\Phi_\infty$. Moreover, in the expected reachability
reward case, we assume that the reward structure used in the query is nonnegative,
i.e.\ $r_A(s,\mathbf{a})\geq 0$ and $r_S(s)\geq 0$ for all reachable states
$s$ and enabled joint actions $\mathbf{a}\in A(s)$, and that
$r_S(s)+r_A(s,\mathbf{a})>0$
for every reachable state $s\notin T$ and every enabled joint action
$\mathbf{a}\in A(s)$. Then
$\mathrm{val}(\tilde{\mathcal{G}}, C, \Phi_\infty)
=
\mathrm{val}(\mathcal{G}, C, \Phi_\infty)$.
\end{cor}

The full proof is given in Appendix~\ref{app:quotient-unbounded-proof}.

\subsection{Combining Counter Abstraction and Action Orbit Reduction}\label{sec:ao-on-quotient}

In the previous section, we showed how counter abstraction can be used to reduce the
number of states of the CSG, while the values of the query remain the same
(Theorem~\ref{thm:quotient} and Corollary~\ref{cor:quotient-unbounded}). While this is
beneficial, since we need to explore fewer states, we still have to consider all the joint
actions enabled at each representative state. For this reason, we now explain how
action orbit reduction can be applied to the quotient CSG to reduce these joint actions
as well.

In order to do this, we group the orbit players at each representative state according
to their local state tuple and enabled action types. If we permute the players in such a
player group, the state stays the same and the permuted joint action is still enabled.
We know from condition~\textup{(O1$'$)} that this permutes the concrete successors
without changing their probabilities. For example, consider a state of the extended
patrol game in which $d_1$ and $d_2$ are in the same quadrant and have the same
enabled action types. Under the original joint action, consider a successor state
with $d_1$ in $\mathit{NE}$ and $d_2$ in $\mathit{SE}$. If we swap their actions, the corresponding state
with $d_1$ in $\mathit{SE}$ and $d_2$ in $\mathit{NE}$ is reached with the same probability.
Since each successor and its permutation have the
same representative, summing the probabilities of all successors mapped to each
representative gives the same quotient distribution for the two joint actions.
As a result, condition~\textup{(O1)} holds in the quotient CSG within each player group.

For \textup{(O2$'$)}, note that permuting players within a group leaves the representative state
unchanged. In particular, the action rewards which we would add in a reward
query agree for the two joint actions, as required in \textup{(O2)}. For a given move
of the intruder in the extended patrol game, swapping the actions of the two
defenders gives the same entry of the payoff matrix. This holds whichever move the
intruder chooses, so that we have two copies of the whole row. In general the orbit
players are on the same side of the coalition partition. If they are on the coalition
side we obtain repeated rows, while on the adversary side we obtain repeated
columns.

Therefore, Theorem~\ref{thm:soundness} allows us to keep one copy of each, so we
still compute the same value at the representative state. By
Theorem~\ref{thm:quotient}, this is also the value of each original state with
this representative, which gives the finite-horizon values. For unbounded
reachability probabilities, we take the limit of the same iterates as in
Corollary~\ref{cor:quotient-unbounded}, and the same holds for expected
reachability rewards when the reward assumptions of
Corollary~\ref{cor:quotient-unbounded} are satisfied (see
Appendix~\ref{app:quotient-unbounded-proof}).

Furthermore, we can apply the reduction to several sets of players in any order, as long as
no two sets share a player and the assumptions hold for each set. This is because
changing the order of the players in one set or applying its representative function
does not affect the players in the other sets.
\space
\section{Implementation Details}\label{sec:tool-support}
In this section, we describe our implementation in PRISM-games 3.2.4, namely the
construction of the reduced CSG, successor aggregation and the syntactic checks.
In April 2026, we released an earlier implementation of the three techniques for
PRISM-games 3.2.1 on Zenodo~\cite{evangelidis2026artifact}.
A collection $\mathcal{H}$ of candidate sets of players is specified by the user
(Appendix~\ref{app:check-examples}). After we check the structure of the model
(described below), we construct the reduced CSG on the fly,
as shown in Algorithm~\ref{alg:construction}.
Here, we use $\tilde S$ to denote the set of representative states found so far,
and $W$ to denote those waiting to be explored.
For each representative state, we first group
the orbit players according to their local states and enabled action types, and
enumerate representatives of their joint actions. We then compute the successor
probabilities for each of these actions, either via the aggregated computation
or via the explicit construction.

\begin{algorithm}[!t]
\caption{Construction of the reduced CSG}\label{alg:construction}
\small
\algtext*{EndIf}
\algtext*{EndFor}
\algtext*{EndWhile}
\begin{algorithmic}[1]
\Require CSG $\mathcal G$ with initial state $\bar s$, sets of players $\mathcal H$,
         action type map $\tau$ and representative function $\repf$
\Ensure Reduced CSG $\tilde{\mathcal G}$ with initial state $\repf(\bar s)$
\State $\tilde S\gets\{\repf(\bar s)\}$; $W\gets\tilde S$
\While{$W\ne\varnothing$}
  \State Remove $\tilde s$ from $W$ and add it to $\tilde{\mathcal G}$ with $L(\tilde s)$ and $r_S(\tilde s)$
  \State $P\gets\Call{Partition}{\tilde s}$\phantomsection\label{line:partition}
  \ForAll{$\mathbf a\in\Call{Representatives}{\tilde s,P}$}\phantomsection\label{line:representatives}
    \State $\mu\gets\Call{Aggregate}{\tilde s,\mathbf a}$\phantomsection\label{line:aggregate}
    \If{\textsc{Aggregate} returns no distribution}
      \State $\mu\gets\Call{ExplicitSuccessors}{\tilde s,\mathbf a}$\phantomsection\label{line:explicit-successors}
    \EndIf
    \State Add the choice $(\mathbf a,\mu)$ with reward $r_A(\tilde s,\mathbf a)$ to state $\tilde s$ in $\tilde{\mathcal G}$
    \ForAll{$\tilde s'$ with $\mu(\tilde s')>0$ and $\tilde s'\notin\tilde S$}
      \State Add $\tilde s'$ to both $\tilde S$ and $W$
    \EndFor
  \EndFor
\EndWhile
\State \Return $\tilde{\mathcal G}$
\end{algorithmic}
\end{algorithm}

The \textsc{Partition} procedure (Algorithm~\ref{alg:construction}, line~\ref{line:partition})
first partitions each set $H \in \mathcal H$ by local state tuple
and enabled action types, as described in Section~\ref{sec:ao-on-quotient}.
In PRISM-games, players are specified using modules of guarded commands which
can synchronise on action labels (Figure~\ref{fig:syntactic-checks}a). Therefore, for each
orbit player, we also consider the enabled commands in its modules.
For each such command, we count the number of other players in each player group
that participate in its synchronisation. Players outside the sets in $\mathcal H$ are
considered individually. We compare these synchronisation patterns for each
action type and split a player group if they differ between its players
(see the paragraph after Theorem~\ref{thm:soundness}). Since
splitting one player group can affect these comparisons for players in other
player groups, we repeat the process until the partition is unchanged.

Once the partition is fixed, the \textsc{Representatives} procedure
(Algorithm~\ref{alg:construction}, line~\ref{line:representatives}) generates one joint
action for each combination of vectors of action counts for the player groups and enabled actions of
players outside the sets in $\mathcal H$.
For a player group $H_j(s)$ with $k_j=|H_j(s)|$ players and $m$ enabled action types,
we consider how many players choose each type. These counts sum to~$k_j$,
since each player chooses one action. For each vector of action counts, we assign the action types to successive players, giving each type to
the number of players specified by its count. This allows us to generate
$\binom{m+k_j-1}{k_j}$ representatives instead of performing a full enumeration
of the $m^{k_j}$ concrete profiles.

Algorithm~\ref{alg:construction} can also be used for action orbit reduction
without counter abstraction. In this case, we set $\repf(s)=s$, so the states
remain unchanged, and require the assumptions of Theorem~\ref{thm:soundness}.
In our implementation, \textsc{Partition} does not use the local state tuples
when counter abstraction is disabled. Moreover, action orbit reduction without
counter abstraction is disabled by default when the orbit players have local
variables.

\medskip\noindent
\textbf{Successor aggregation.}
The \textsc{Aggregate} and \textsc{ExplicitSuccessors} procedures
(Algorithm~\ref{alg:construction}, lines~\ref{line:aggregate} and~\ref{line:explicit-successors}, respectively)
both compute the quotient
transition distribution $\mu=\tilde{\delta}(\tilde s,\mathbf a)$ of
Section~\ref{sec:counter-abs}. For each representative successor, this means
adding the probabilities of all concrete successors which map to it.
In the aggregated computation, we first group players by their source
local state tuple and selected action type. For each class, we consider how
many players reach each local successor and compute the multinomial probabilities
of these counts. We then take each combination of these counts across the classes, multiply their
multinomial probabilities and add the counts of each local successor to get the
total counts for the orbit players. Once we include the deterministic updates of
the other players and shared variables, we sum the probabilities of all
combinations which map to the same representative successor. For $t$ players in one class with
two common outcomes, there are $t+1$ possible counts with binomial probabilities
instead of $2^t$ concrete outcomes.

\begin{prop}[Exactness of successor aggregation]\label{prop:succagg}
For a set of players $H \subseteq N$, consider a representative state
$\tilde{s}$ and a joint action $\mathbf{a} \in A(\tilde{s})$. Suppose that the
probabilistic updates of the players in~$H$ are independent and change only the
local variables of the player to which they belong. We also assume that the successor values of the variables of the players
outside $H$ and of the shared variables are determined by $\tilde{s}$ and $\mathbf{a}$. Furthermore, if two players in $H$ have the same
local state and their actions in~$\mathbf{a}$ have the same type, their
probabilistic updates must have the same distribution.
Then the aggregated computation described above gives exactly the same quotient transition
probabilities as the explicit construction.
\end{prop}
A proof is given in Appendix~\ref{app:succagg-proof}.

For the aggregated computation of Proposition~\ref{prop:succagg}, we focus on the
cases where the reduction uses a single set of orbit players, with one local
variable per player. We check the selected commands against the update patterns
described in Appendix~\ref{app:succagg-example} and, if they match, attempt to
compute the distribution from the successor counts. If the commands do not
match these patterns or a limit on the size of the computation is reached, the current
implementation uses \textsc{ExplicitSuccessors}, which enumerates the concrete
successors. In Appendix~\ref{app:succagg-example}, we describe the additional
restrictions on the computation in more detail, along with an example.

\begin{figure}[!t]
\footnotesize
\noindent\textbf{(a) Synchronisation check}
\par\smallskip
\noindent\begin{minipage}[t]{0.485\columnwidth}
\centering\failtag
\begin{lstlisting}[style=prism,aboveskip=3pt,belowskip=0pt,xleftmargin=4pt,xrightmargin=4pt,framesep=3pt]
[a1, (*@\prismbad{e1}@*)] true -> true;
[a2, (*@\prismbad{e2}@*)] true -> true;
\end{lstlisting}
\end{minipage}\hfill
\begin{minipage}[t]{0.485\columnwidth}
\centering\passtag
\begin{lstlisting}[style=prism,aboveskip=3pt,belowskip=0pt,xleftmargin=4pt,xrightmargin=4pt,framesep=3pt]
[a1, (*@\prismgood{e1}@*)] true -> true;
[a2, (*@\prismgood{e1}@*)] true -> true;
\end{lstlisting}
\end{minipage}
\par\smallskip\noindent
Actions \texttt{e1} and \texttt{e2} belong to different players outside~$H$.

\medskip\noindent\textbf{(b) Dependency check}
\par\smallskip
\noindent\begin{minipage}[t]{0.485\columnwidth}
\centering\failtag
\begin{lstlisting}[style=prism,aboveskip=3pt,belowskip=0pt,xleftmargin=4pt,xrightmargin=4pt,framesep=3pt]
[a1] (*@\prismbad{x2 = 0}@*) -> (x1'=1);
[a2] x2 = 0 -> (x2'=1);
\end{lstlisting}
\end{minipage}\hfill
\begin{minipage}[t]{0.485\columnwidth}
\centering\passtag
\begin{lstlisting}[style=prism,aboveskip=3pt,belowskip=0pt,xleftmargin=4pt,xrightmargin=4pt,framesep=3pt]
[a1] (*@\prismgood{x1 = 0}@*) -> (x1'=1);
[a2] x2 = 0 -> (x2'=1);
\end{lstlisting}
\end{minipage}
\par\smallskip\noindent
Variables \texttt{x1} and \texttt{x2} are local to \texttt{p1} and \texttt{p2}, respectively.
\caption{Examples of syntactic checks on PRISM command excerpts.
In each listing, the first and second commands belong to \texttt{p1} and
\texttt{p2}, respectively, with $H=\{\texttt{p1},\texttt{p2}\}$ and
$\tau(\texttt{a1})=\tau(\texttt{a2})$.}
\label{fig:syntactic-checks}
\end{figure}
\space

\medskip\noindent\textbf{Syntactic checks.}
The syntactic checks comprise two parts: the first, which we refer to as the
structural checks, is applied to each set $H \in \mathcal{H}$ before
constructing the reduced model; the second checks the coalition and the
property after construction. The orbit players must have corresponding local variables with the same types and
ranges, and, for each action type, the corresponding commands must synchronise with
the same players outside~$H$. We also check for unsupported reads of the local
variables of another orbit player, and for potentially competing writes, i.e.\ global
variables which are assigned both in the module of an orbit player and in another
module. Finally, we exchange two orbit players and check that the commands remain
the same, where we also consider the commands in the other modules and keep the
commands grouped by module (Appendix~\ref{app:check-examples}).
Figure~\ref{fig:syntactic-checks} illustrates the synchronisation and dependency
checks.
In (a), the commands synchronise with different external players;
using the same external action makes this check pass. In (b), the first
command reads another orbit player's local variable; changing its guard to
read its own local variable makes this check pass.

Each set $H$ must be contained entirely
in the coalition or its complement, which is what allows us to pair every
remaining coalition joint action with every remaining adversary joint action in
the two-player game of Section~\ref{sec:prelim}. Furthermore, the property and
queried rewards must not distinguish between its players. If the coalition
condition does not hold, the query is rejected.

These checks detect several common syntactic violations of the semantic
assumptions used above, but passing them does not guarantee that these
assumptions hold.
We describe these checks in more detail in Appendix~\ref{app:check-examples}.
\space
\section{Experimental Evaluation}\label{sec:experiments}

\subsection{Experimental Setup}\label{sec:exp-setup}

\begin{table*}[tp]
\centering
\caption{Overview of evaluation models and instances ($k$ denotes the number of symmetric players).}
\label{tab:eval-models}
{\fontsize{8}{10}\selectfont
\setlength{\tabcolsep}{3.8pt}
\renewcommand{\arraystretch}{1.12}
\begin{tabular*}{\linewidth}{@{\extracolsep{\fill}}lllll@{}}
\toprule
Exp. & Model & Instances & Property & Purpose \\
\midrule
E1 & Stateless resource selection & $k{=}2$--$15$ & $\mathrm{R}_{\max}[\mathrm{C}^{\le 1}]$ & AO \\
E2 & Grid patrol ($5{\times}5$ grid) & $k{=}2$--$9$ & $\mathrm{R}_{\max}[\mathrm{C}^{\le h}]$ & AO \\
E3 & Binary consensus & $k{=}2$--$20$ & $\mathrm{P}_{\max}[\mathrm{F}^{\le h}\,\mathit{goal}]$ & CA, AO, SA \\
   &                  & $k{=}2$--$8$  & $\mathrm{R}_{\min}[\mathrm{F}\,\mathit{goal}]$ & \\
E4 & SIS infection & $k{=}2,4,\ldots,16$ & $\mathrm{P}_{\max}[\mathrm{F}^{\le h}\,\mathit{allHealthy}]$ & CA, SA \\
E5 & 5 PRISM-games models & 1 per model & Model-specific (Appendix~\ref{app:setup-details}) & Applicability \\
E6 & Grid patrol variant & $k{=}4$--$9$ & $\mathrm{R}_{\max}[\mathrm{C}^{\le h}]$ & Partitioning \\
E7 & Public good game & $k{=}2$--$4$ & $\mathrm{R}_{\max}[\mathrm{C}^{\le h}]$ & CA vs CA+AO \\
E8 & Two-group consensus & 6 $(k_A,k_B)$ pairs & $\mathrm{P}_{\max}[\mathrm{F}^{\le h}\,\mathit{goal}]$, $\mathrm{R}_{\min}[\mathrm{F}\,\mathit{goal}]$ & Multi-group \\
E9 & Multi-user jamming & $k{=}2$--$8$ & $\mathrm{R}_{\max}[\mathrm{C}^{\le h}]$ & AO \\
E10 & Aloha backoff & $k{=}2$--$6$ (3--7 users) & $\mathrm{P}_{\max}[\mathrm{F}\,\mathit{done}]$ & CA vs CA+AO \\
\bottomrule
\end{tabular*}
}
\end{table*}

We organise the evaluation around the following three research questions.
\\
\textbf{RQ1 (Scalability).} How does the method scale as the number of symmetric players~$k$ increases?
\\
\textbf{RQ2 (Applicability and checks).} When is the reduction applicable, does it give the same result as the unreduced approach, and when do the validation checks disable it or reject the query?
\\
\textbf{RQ3 (Ablation).} What is the impact of action orbit reduction, counter abstraction and successor aggregation, both on model size and on verification time?

\noindent\textbf{Evaluation models.}
We consider nine parametric CSG models, which we refer to as
E1--E4 and E6--E10. For each of these models except E8, we obtain different
instances by varying the number of symmetric players, which we denote as~$k$.
In E8, the coalition consists of two sets of symmetric players, and each
instance is specified by their sizes $k_A$ and $k_B$, where $k = k_A + k_B$.
For all parametric models, the coalition consists of these symmetric players,
i.e.\ the orbit players of Section~\ref{sec:typing-groups}, and for this reason
$k$ is also the number of players in the coalition.
In addition, we include five existing
CSG models (E5) from the PRISM-games distribution.
An overview of these models is shown in Table~\ref{tab:eval-models}.

The stateless resource selection (E1), grid patrol (E2) and multi-user jamming
(E9, based on~\cite{knps2018qest}) models allow us to evaluate action orbit
reduction when the orbit players have no local variables.
We also include a variant of the grid patrol model (E6) in which two defenders
have restricted actions, so that the defenders are partitioned into two player
groups according to their enabled action types (Definition~\ref{def:localgroup}).

We use the binary consensus model (E3) to evaluate the combination of all three
techniques. In this model, each coalition player has a binary local variable, and
at each step it can either keep the same value or try to change it, which
succeeds with probability 0.9 or 0.6, while the adversary chooses which of the
two probabilities is used in the next step.
We use two queries for this model. The first is the bounded query
$\langle\!\langle C \rangle\!\rangle\,\mathrm{P}_{\max=?}[\mathrm{F}^{\le 3}\,\mathit{goal}]$,
which maximises the probability of reaching a state where the local variables of all coalition players
are 1 within three steps. The second is the unbounded query
$\langle\!\langle C \rangle\!\rangle\,\mathrm{R}^{\mathit{steps}}_{\min=?}[\mathrm{F}\,\mathit{goal}]$,
which minimises the expected number of steps until such a state is reached.

In the \emph{two-group consensus} model (E8), two sets of
orbit players, of sizes $k_A$ and $k_B$, form a single coalition, where the
players that belong to the first set have two actions, while the players that
belong to the second set have three.
We denote the instances by $k_A{\times}k_B$, and use the same two queries as for E3.
We also consider the SIS infection model (E4), in which each coalition player
has a binary local variable and only one enabled action at every state, which
means that action orbit reduction leaves the choices unchanged and only counter
abstraction and successor aggregation have an effect.

Furthermore, we scale the \emph{public good game} (E7) from
PRISM-games~\cite{dp2020prismgames} (\texttt{public\_good\_game2}).
We also scale the existing Aloha backoff case study (E10) to $n = k + 1$ users
($k$ symmetric coalition users and one adversary), where each user has
five local variables. The query is given in Appendix~\ref{app:setup-details},
where we also show that the assumptions of Theorem~\ref{thm:quotient}
and Corollary~\ref{cor:quotient-unbounded} hold for this model.

\smallskip\noindent\textbf{Environment and methodology.}
Our implementation is based on the explicit-state engine (\texttt{-explicit})
of PRISM-games 3.2.4, using OpenJDK 23.0.2, and in all experiments we disabled
optional precomputation (\texttt{-nopre}). We ran the experiments on a 16\,GB
RAM Amazon EC2 \texttt{c7i.2xlarge} machine with an 8-vCPU Intel Xeon Platinum
8488C processor, running Ubuntu 22.04.5 LTS. In what follows, we compare the
reduced configurations with our implementation without CA, AO and SA, referred
to as \NoRed{}. The reason for using \NoRed{}
instead of an unmodified version of PRISM-games 3.2.4 is that we removed
unnecessary overhead in the construction of linear programs and omitted the
check for duplicate choices in both \NoRed{} and the reduced configurations. Therefore,
we use \NoRed{} to measure the effect of the reductions. For
completeness, we also report the measurements for the unmodified version in
Appendix~\ref{app:detailed}; where both complete, it is up to $51.7\times$
slower due to these two overheads.
For the main experiments, we set a timeout of 300\,s and a limit of 1\,GB for the
Java heap per execution. If the first execution of a configuration times out (TO),
runs out of memory (OOM) or is rejected by the syntactic checks, we do not
repeat it; otherwise, we run the remaining 19 executions and report the
median of each measurement over those that complete. For each execution, the total runtime is the sum of the model
construction and model checking times, and the speedups are computed from the
median times before rounding.

Apart from E5 and E7, where we test all three validation modes (Default,
Relaxed and Strict, described in Appendix~\ref{app:check-examples}), and E10,
which uses Relaxed mode, we use Default mode in all experiments. In all three
modes, when a structural check fails on a set of players, we first check
whether smaller subsets of these players pass the checks. If a structural or
property check still fails, Default mode restricts or disables the reduction,
while Relaxed and Strict reject the query. Unlike Default and Relaxed, Strict
rejects all reads of another player's local variables in the same set.

\begin{figure*}[t]
  \centering
  \includegraphics[width=\linewidth]{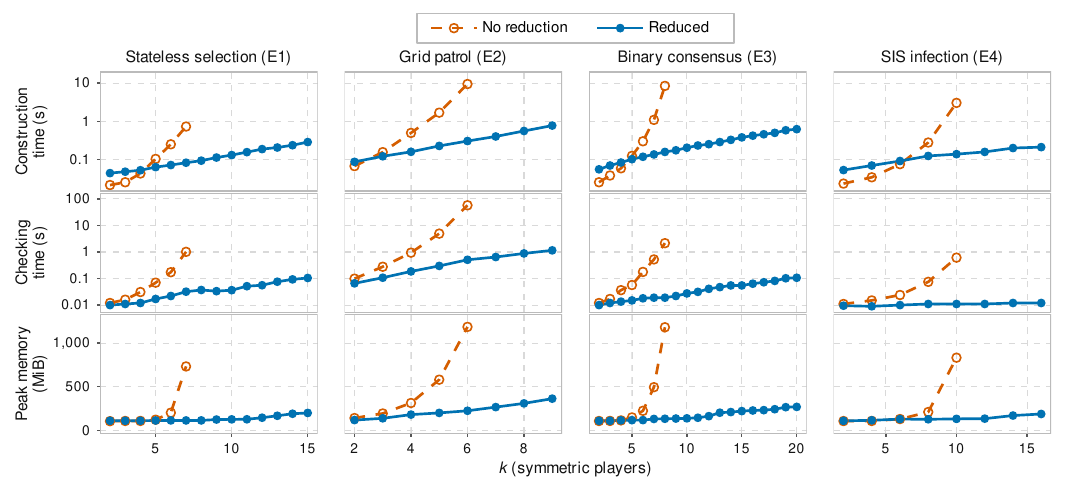}
  \caption{RQ1 scalability: model construction time (top), model checking time (middle), and peak memory (bottom) vs.\ symmetric players~$k$ (E1 to E4).}\label{fig:rq1-build}
  \end{figure*}

\subsection{Results}
With the 300\,s timeout and 1\,GB heap limit, we are able to verify 37 more
model instances with the reductions enabled than with \NoRed{}, and there is no
instance solved by \NoRed{} on which a reduced configuration times out or runs out of memory.
Apart from the invalid AO configuration in Table~\ref{tab:k8-main}, in every
experiment where both produce a numerical result (including the unbounded
reward queries on E3 and E8 in Table~\ref{tab:unbounded-main}, the comparisons
with the unmodified release, and the nonzero-sum equilibrium queries on
\texttt{medium\_access3} and \texttt{medium\_access\_count3} in E5, which fall
outside the zero-sum fragment of Section~\ref{sec:prelim}), the two values
differ by less than $10^{-6}$. In Table~\ref{tab:validity}
(Appendix~\ref{app:validity}), we show the breakdown by experiment, and we
present the detailed measurements in Appendix~\ref{app:detailed}.

\smallskip\noindent\textbf{Scalability (RQ1).}
One can observe from Figure~\ref{fig:rq1-build} that our reduction approach improves
both model construction and model checking as~$k$ increases.
In the grid patrol model (E2), for example, when $k=6$
the median total runtime is 67.04\,s for \NoRed{} and 0.809\,s with AO,
which is a speedup of $82.9\times$. \NoRed{} runs out of memory when
$k=7$, while AO verifies the instance with $k=9$ in less than 2\,s.
On the stateless resource selection model (E1), when $k=7$ AO reduces the
median total runtime from 1.754\,s to 0.116\,s ($15.1\times$ faster), and it
verifies $k=15$ in less than 0.5\,s whereas \NoRed{} runs out of memory when
$k=8$. The results for binary consensus (E3) and SIS infection (E4) with
CA+AO+SA follow a similar pattern. Furthermore, on the multi-user jamming model
(E9), when $k=4$, enabling AO reduces the number of choices from 148{,}512 to
20{,}332, and the median total runtime is 1.018\,s compared to 4.926\,s for
\NoRed{} (Table~\ref{tab:e9-detail} in Appendix~\ref{app:scalability}). For
$k \ge 5$, \NoRed{} either times out or runs out of memory. On the other hand,
AO verifies all instances up to $k=8$, where the median total runtime is
3.60\,s.

On the Aloha model (E10), \NoRed{} verifies instances with up to four users
within the 300\,s and 1\,GB limits, while both CA and CA+AO verify up to six
users (Table~\ref{tab:e10-detail} in Appendix~\ref{app:e10-results}). For six
users ($n=6$), CA constructs 412{,}353 choices and CA+AO constructs 411{,}836,
and their total runtimes are almost the same.
This small difference can be explained by the fact that the quotient model has 411{,}419 states, which means that almost every state has only one enabled joint action, and as a result most of the improvement on this model comes from counter abstraction.
By increasing the heap to 8\,GB, \NoRed{} solves the instance with five users,
but does not solve the instance with six users, even with a timeout of 3,600\,s.
On the other hand, when CA+AO is used, we are able to solve the instance with
seven users in 84.40\,s (one attempt per configuration;
Appendix~\ref{app:e10-heap-checks}).

\begin{table}[t]
\centering
\caption{Unbounded expected reachability reward (Corollary~\ref{cor:quotient-unbounded}): median total runtime in seconds.}
\label{tab:unbounded-main}
\setlength{\tabcolsep}{3.5pt}
{\footnotesize
\begin{tabular}{@{}llrrrrr@{}}
\toprule
 & & \multicolumn{2}{c}{States} & \multicolumn{2}{c}{Total runtime (s)} & \\
\cmidrule(lr){3-4}\cmidrule(lr){5-6}
Model & Inst. & Full & Red. & No red. & Reduced & Speedup \\
\midrule
E3 & $k{=}2$ & 8 & 6 & 0.056 & 0.080 & 0.7$\times$ \\
E3 & $k{=}3$ & 16 & 8 & 0.085 & 0.102 & 0.8$\times$ \\
E3 & $k{=}4$ & 32 & 10 & 0.161 & 0.117 & 1.4$\times$ \\
E3 & $k{=}5$ & 64 & 12 & 0.520 & 0.154 & 3.4$\times$ \\
E3 & $k{=}6$ & 128 & 14 & 1.590 & 0.191 & 8.3$\times$ \\
E3 & $k{=}7$ & 256 & 16 & 5.196 & 0.210 & 24.8$\times$ \\
E3 & $k{=}8$ & 512 & 18 & 26.90 & 0.247 & 108.9$\times$ \\
\addlinespace
E8 & $2{\times}2$ & 32 & 18 & 0.396 & 0.231 & 1.7$\times$ \\
E8 & $3{\times}3$ & 128 & 32 & 5.636 & 0.925 & 6.1$\times$ \\
E8 & $4{\times}4$ & - & 50 & \emph{OOM} & 2.857 & - \\
E8 & $5{\times}5$ & - & 72 & \emph{TO} & 41.78 & - \\
E8 & $6{\times}4$ & - & 70 & \emph{TO} & 24.92 & - \\
E8 & $8{\times}3$ & - & 72 & \emph{TO} & 42.16 & - \\
\bottomrule
\end{tabular}}
\end{table}

For the unbounded expected reachability reward query
$\langle\!\langle C \rangle\!\rangle\,\mathrm{R}^{\mathit{steps}}_{\min=?}[\mathrm{F}\,\mathit{goal}]$
on E3 and E8, we use a reward of~1 in every state, which satisfies the positivity
assumption of Corollary~\ref{cor:quotient-unbounded}
(Table~\ref{tab:unbounded-main}). For E3 when $k=8$, CA+AO+SA is $108.9\times$ faster than \NoRed{}. For $k \le 3$, verification takes longer with CA+AO+SA than with the reductions disabled. This
stems from the fact that, for these small models, the additional construction
time is larger than the time saved during model checking. Moreover, for E8, CA+AO completes the four instances on which \NoRed{} fails.

{\emergencystretch=1em
\smallskip\noindent\textbf{Applicability and checks (RQ2).}
In Table~\ref{tab:applicability-main}, we show the state and choice counts for E5, E7 and E6. For \texttt{rps3}, \texttt{medium\_access3}, \texttt{medium\_\allowbreak access\_\allowbreak count3} and \texttt{aloha\_backoff3} (E5), there is a decrease of 33\% to 46\% in the number of choices, while for \texttt{public\_good} (E7) the choices drop by up to 95\% (from 1{,}500{,}194 to 80{,}308 when $k=4$). When two defenders in the grid patrol variant (E6) have restricted actions, partitioning the defenders by their enabled action types at each state reduces the choices when $k=6$ from 65{,}625 to 7{,}350 (a factor of 8.9). Similarly, in the initial state of the $4{\times}4$ two-group consensus model (E8), we obtain 75 representatives instead of 1{,}296 joint actions for the coalition (Table~\ref{tab:e8-detail}).\par}

\begin{table}[t]
\centering
\caption{Model sizes for E5, E7 and the E6 grid patrol variant with restricted actions.}
\label{tab:applicability-main}
\setlength{\tabcolsep}{2.5pt}
{\footnotesize
\begin{tabular}{@{}lrrrrrr@{}}
\toprule
 & & \multicolumn{2}{c}{States} & \multicolumn{2}{c}{Choices} & \\
\cmidrule(lr){3-4}\cmidrule(lr){5-6}
Model & $k$ & Full & Red. & Full & Red. & Factor \\
\midrule
\texttt{rps3} & 2 & 1 & 1 & 27 & 18 & 1.5$\times$ \\
\texttt{medium\_access3} & 2 & 151 & 92 & 629 & 357 & 1.8$\times$ \\
\texttt{medium\_access\_count3} & 2 & 892 & 496 & 2{,}684 & 1{,}444 & 1.9$\times$ \\
\texttt{aloha\_backoff3} & 2 & 16{,}460 & 8{,}975 & 16{,}528 & 9{,}015 & 1.8$\times$ \\
\texttt{public\_good\_k2} & 2 & 129 & 77 & 3{,}186 & 1{,}670 & 1.9$\times$ \\
\texttt{public\_good\_k3} & 3 & 381 & 111 & 44{,}162 & 8{,}522 & 5.2$\times$ \\
\texttt{public\_good\_k4} & 4 & 3{,}169 & 337 & 1{,}500{,}194 & 80{,}308 & 18.7$\times$ \\
\texttt{user-centric} & 3 & 7{,}825 & 7{,}825 & 24{,}020 & 24{,}020 & disabled \\
E6 grid patrol & 6 & 25 & 25 & 65{,}625 & 7{,}350 & 8.9$\times$ \\
\bottomrule
\end{tabular}}
\end{table}

For the models in E5 and E7, Default mode disables the reduction only on
\texttt{user-centric}, since the three requesters synchronise with different
providers, and for the same reason Relaxed mode rejects this model. In Strict
mode, \texttt{user-centric}, \texttt{aloha\_backoff3} and the
\texttt{public\_good}-based models are all rejected, because their commands
read local variables of other orbit players. On the other hand, Default and Relaxed
accept \texttt{aloha\_backoff3} and the \texttt{public\_good}-based models, as
these reads only appear in symmetric expressions.

\begin{figure}[t]
\centering
\includegraphics[width=\columnwidth]{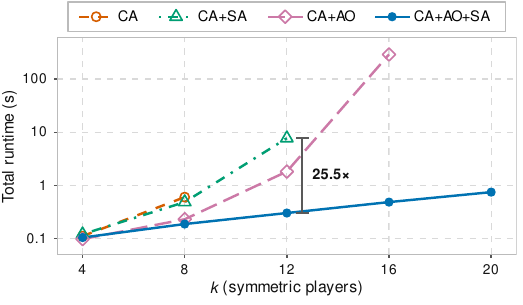}
\caption{E3 scaling ablation: median total runtime vs.\ symmetric players~$k$.}
\label{fig:rq3-scaling}
\end{figure}

\smallskip\noindent\textbf{Ablation (RQ3).}
In Figure~\ref{fig:rq3-scaling}, we compare CA, CA+SA, CA+AO and CA+AO+SA on
binary consensus (E3) for $k=4,8,12,16,20$; the setup and complete measurements
are shown in Appendix~\ref{app:e3-ablation}.

When $k=12$, CA+SA, CA+AO and CA+AO+SA all construct 26 states and complete all
20 executions, with median total runtimes of 7.701\,s, 1.819\,s and
0.302\,s, respectively. Here, if we add AO to CA+SA, the number of choices drops from 212{,}992 to
1{,}820 and the total runtime decreases by a factor of 25.5 (a similar speedup
is observed with an 8\,GB heap; Appendix~\ref{app:resource-limits}). Moreover,
with SA enabled as well, CA+AO+SA is $6.0\times$ faster than CA+AO on the same
instance.

Figure~\ref{fig:rq3-scaling} shows how the four configurations scale with~$k$.
When $k=4$, adding SA slightly increases runtime, while when $k=8$ adding AO to
CA+SA and adding SA to CA+AO reduce runtime by factors of 2.6 and 1.2,
respectively. For larger~$k$, CA times out when $k=12$ and runs out of memory when
$k=16,20$, while CA+SA times out when $k=16$ and runs out of memory when $k=20$. With AO enabled, CA+AO reaches
$k=16$ near the 300\,s limit (completing 14 of 20 executions with a median of
289.7\,s, while the remaining six time out) before timing out when $k=20$.
On the other hand, CA+AO+SA completes all 20 executions for each of the five
values of~$k$, with median total runtimes of 0.485\,s when $k=16$ and
0.746\,s when $k=20$. All configurations in Figure~\ref{fig:rq3-scaling} that
complete for the same~$k$ compute the same reachability probability.

\begin{table}[t]
\centering
\caption{Model sizes and results of the E3 ablation for $k{=}8$.}
\label{tab:k8-main}
\setlength{\tabcolsep}{4pt}
{\footnotesize
\begin{tabular}{@{}lrrrr@{}}
\toprule
Configuration & States & Choices & Transitions & Result \\
\midrule
No reduction & 512 & 262{,}144 & 6{,}718{,}464 & 0.878943 \\
AO (invalid) & 512 & 9{,}216 & 523{,}264 & 0.557101 \\
CA & 18 & 9{,}216 & 46{,}080 & 0.878943 \\
CA+SA & 18 & 9{,}216 & 46{,}080 & 0.878943 \\
CA+AO & 18 & 660 & 3{,}300 & 0.878943 \\
CA+AO+SA & 18 & 660 & 3{,}300 & 0.878943 \\
\bottomrule
\end{tabular}}
\end{table}

For $k=8$, if we use only AO, the value that we obtain is not correct
(0.5571 instead of 0.8789; Table~\ref{tab:k8-main}). In this model, the transition
probabilities between concrete states depend on which orbit player chooses
each action, and as a result (O1) does not hold. For this reason, our implementation disables
this configuration by default when the orbit players have local variables
(Section~\ref{sec:tool-support}).

We also compare CA with CA+AO on the public good model (E7) and on the
two-group consensus model (E8), with successor aggregation disabled
(Appendices~\ref{app:e7-ablation} and~\ref{app:resource-limits}). For E7, when
$k=4$, both configurations have 337 states, but adding AO reduces the number of
choices from 179{,}138 to 80{,}308 and the total runtime by a factor of 1.84. For
E8 ($4{\times}4$), both have 50 states, but AO reduces the choices from 129{,}600
to 17{,}640 and the total runtime by a factor of 15.4. Also, when the size of
each set increases to five ($5{\times}5$), CA times out whereas CA+AO
completes in 38.01\,s (similar results are observed with an 8\,GB heap;
Appendix~\ref{app:resource-limits}).

\space
\section{Related Work}\label{sec:related}

Symmetry reduction is a well-established technique that has been used both on non-probabilistic models~\cite{clarke1996symmetry,emerson1996symmetry,norris1993symmetry,sistla2004employing,miller2006symmetry} and on Markov chains and MDPs~\cite{dp2006symmetry,donaldson2006symmetry,donaldson2009symmetry}, where the main focus is on quotienting the state space.
Applications also include models with synchronisation~\cite{valkov2025synchronisation}, infinite-state games with finite branching and ATL$^{*}$ model checking~\cite{markey2014symmetry}, and temporal-epistemic model checking using symmetries between agents~\cite{cohen2009temporal-epistemic-symmetry} and data values~\cite{cohen2009data-symmetry}.
Furthermore, counter abstraction has been applied to the parameterised verification of robot and probabilistic swarm systems~\cite{kouvaros2015counterabstraction,lomuscio2019counterabstraction}.
In the context of two-player games, counting abstractions are also studied in~\cite{raskin2005gamesforcountingabstractions}.
State and action abstractions have been proposed for finite-horizon stochastic
games, with bounds on how much a player can gain in the original game by
deviating from an equilibrium computed in the abstract game~\cite{sandholm2012lossy}.
Action counts are also used in anonymous games, where a player's utility depends on its own action and on how many of the other players choose each action~\cite{daskalakis2007equilibria}.
Similarly,~\cite{lee2026delac} studies team-symmetric Nash equilibria in multi-agent reinforcement learning, where players in a team sample actions independently from a shared mixed strategy, and their common payoff depends on how many players from each team choose each action.
However, both~\cite{daskalakis2007equilibria} and~\cite{lee2026delac} focus on computing Nash equilibria (approximate in the case of~\cite{daskalakis2007equilibria}) over independent player strategies, whereas we verify zero-sum coalition properties in CSGs.

{\emergencystretch=1em
Closest to our work on joint actions is~\cite{pedersen2013roles}, where role-based models are used to compress joint actions in non-probabilistic games while preserving ATL formulas.
In our case, we consider CSGs and also reduce symmetric configurations of the players' local states as well as combinations of probabilistic successor outcomes.
For two-player zero-sum matrix games, symmetry reduction was studied in~\cite{pearson1982reducing}; the matrix reduction in Theorem~\ref{thm:soundness} can be seen as a special case in which rows or columns in the same action orbit are identical.
The same observation is used in~\cite{post2008game} to show that symmetry reduction preserves values in discounted two-player zero-sum Markov games.
In multi-agent learning,~\cite{zinkevich2001symmetry} considers symmetries of states and joint actions for cooperative multi-agent MDPs.
Moreover,~\cite{kang2012symmetries} uses symmetry in partially observable stochastic games to avoid redundant policy evaluations and dominance checks.
Finally,~\cite{koriche2017symmetry} uses symmetry to reduce game-tree search in stochastic games, where minimax values are computed over pure strategies.
In contrast, we construct a smaller quotient CSG directly from joint action representatives and compute minimax values over mixed strategies.\par}
\space
\section{Conclusion}\label{sec:conclusion}
In this paper we have shown how symmetry can be used to reduce the cost of
verifying CSGs. In particular, we construct joint actions from the number of
players choosing each action type, and combine this with counter abstraction
and successor aggregation for players with local variables. We have
implemented the techniques in PRISM-games and given conditions under which the
values of the zero-sum queries considered here remain unchanged. A potential
direction for future work would be to lift strategies from the quotient to the
original CSG and extend the approach to nonzero-sum properties.
\space

\clearpage
\appendices
\raggedbottom
\renewcommand{\theHsection}{appendix.\arabic{section}}

\section{Proof of Theorem~\ref{thm:soundness}}\label{app:soundness-proof}

\begin{proof}
Note that by applying action orbit reduction, we only remove joint actions from
the game, which means that the original and reduced CSGs have the same state
space~$S$. Let $v^{(t)}$ and $\hat v^{(t)}$ denote the values computed at
iteration~$t$ of value iteration in the original and reduced games,
respectively (Section~\ref{sec:prelim}). We show by induction on~$t$ that
$\hat v^{(t)}(s)=v^{(t)}(s)$ for all reachable states $s\in S$.

\emph{Base case} ($t=0$).
For reachability probabilities, both computations start with value~$1$
at the target states and~$0$ elsewhere, while for reward queries the initial
value is~$0$ everywhere. Thus $\hat v^{(0)}(s)=v^{(0)}(s)$ for all $s\in S$.

\emph{Inductive step.}
Assume that the claim holds at iteration $t-1$ for some $t\geq1$, and fix a
reachable state~$s$. If $s$ is a target state of a reachability probability or
expected reachability reward query, its value is~$1$ or~$0$, respectively, in
both computations, which means that $\hat v^{(t)}(s)=v^{(t)}(s)$. Therefore, we
only need to consider the case where value iteration solves a matrix game
at~$s$.

Suppose first that $H\subseteq C$, and fix an enabled joint action
$\mathbf a=(\mathbf a_C,\mathbf a_{\bar C})\in A(s)$ and any
permutation $\pi\in K_H(s)$. Under~$\pi$, only the actions of the players
in~$H$ are permuted, whereas $\mathbf a_{\bar C}$ and the actions of
$C\setminus H$ stay the same. Then $\pi_s(\mathbf a)\in A(s)$
(Definition~\ref{def:localgroup}), and
$\delta(s,\pi_s(\mathbf a))=\delta(s,\mathbf a)$ from
condition~\textup{(O1)}. Furthermore, since $s$ is reachable, any state~$s'$ with
$\delta(s,\mathbf a)(s')>0$ is also reachable, which means that
$\hat v^{(t-1)}(s')=v^{(t-1)}(s')$ by the induction hypothesis. Therefore,
since $\delta(s,\pi_s(\mathbf a))=\delta(s,\mathbf a)$, we have
\[
\sum_{s'\in S}\delta(s,\pi_s(\mathbf a))(s')\cdot\hat v^{(t-1)}(s')
=
\sum_{s'\in S}\delta(s,\mathbf a)(s')\cdot v^{(t-1)}(s').
\]
For reachability probability queries, the entries of the payoff matrices are
equal to these sums (Section~\ref{sec:prelim}), while for reward queries we
also add $r_S(s)$ and the action reward, where
$r_A(s,\pi_s(\mathbf a))=r_A(s,\mathbf a)$ by condition~\textup{(O2)}.
Moreover, since in the reduced game we choose one representative from each action
orbit of~$H$ at~$s$ (Section~\ref{sec:soundness}) and leave the actions of
$C\setminus H$ unchanged, there is a permutation $\pi\in K_H(s)$, independent
of~$\mathbf a_{\bar C}$, that maps $\mathbf a_C$ to a row $\hat{\mathbf a}_C$
of $\hat Z_s^{(t)}$. For this~$\pi$, we obtain
$\hat Z_s^{(t)}(\hat{\mathbf a}_C,\mathbf a_{\bar C})=Z_s^{(t)}(\mathbf a_C,\mathbf a_{\bar C})$.

The fact that the adversary action~$\mathbf a_{\bar C}$ was arbitrary means
that this holds for every entry of the row, so $\hat Z_s^{(t)}$ is obtained
from $Z_s^{(t)}$ by deleting only duplicate rows. To see why this does not change the value, consider a mixed strategy in
the original matrix. We can add together the probabilities assigned to identical rows
and assign their sum to the row that we keep, and in this case every
adversary strategy gives the same payoff as in the original matrix. Also, a reduced strategy can be used in
the original matrix by assigning a probability of~$0$ to the omitted rows.
Consequently,
\[
\mathrm{val}(\hat Z_s^{(t)})=\mathrm{val}(Z_s^{(t)}),
\qquad
\hat v^{(t)}(s)=v^{(t)}(s).
\]
If $H\subseteq\bar C$, the same reasoning applies to columns and mixed
adversary strategies. By condition~\textup{(O3)}, these are the only possibilities.
\qed
\end{proof}

\space
\section{Proof of Theorem~\ref{thm:quotient}}\label{app:quotient-proof}

\begin{proof}
Note that each representative state $\tilde{s}\in\tilde{S}$ is also a state of
the original CSG~$\mathcal{G}$, and has the same enabled actions and
rewards in both games (Section~\ref{sec:counter-abs}). We show by induction
on~$t$ that $\tilde{v}^{(t)}(\repf(s))=v^{(t)}(s)$ for all states $s\in S$.

\emph{Base case} ($t=0$).
For reachability probability queries, by condition~\textup{(O4)}, $\pi(s)$ is
a target state if and only if $s$ is, for every $\pi \in \Pi_H$. Consequently,
states in the same orbit have the same initial value, while for reward queries
the initial value is~$0$ everywhere, so $\tilde{v}^{(0)}(\repf(s))=v^{(0)}(s)$.

\emph{Inductive step.}
Assume that the claim holds at iteration $t-1$ for some $t\geq1$. Fix a
state~$s$, and let $\tilde{s}=\repf(s)$.
If $\Phi$ is either a reachability probability query or an expected
reachability reward query, condition~\textup{(O4)} ensures that $s$ is a target
state if and only if~$\tilde s$ is. If this is the case, both values are~$1$
or~$0$, respectively (Section~\ref{sec:prelim}), so
$\tilde{v}^{(t)}(\tilde s)=v^{(t)}(s)$. Therefore, we only need to consider
the remaining states.

At the representative state~$\tilde{s}$, we first compare the payoff matrix
$\tilde Z_{\tilde s}^{(t)}$ in the quotient game with the payoff matrix
$Z_{\tilde s}^{(t)}$ in the original game. Fix an enabled joint action profile
$\mathbf{a}=(\mathbf{a}_C,\mathbf{a}_{\bar C})\in A(\tilde{s})$.
In the quotient game, $\tilde{\delta}$ sums the probabilities of the concrete
successor states that have the same representative state, and by the induction
hypothesis we obtain
\[
\begin{aligned}
\sum_{\tilde{s}' \in \tilde{S}}\tilde{\delta}(\tilde{s},\mathbf{a})(\tilde{s}')\cdot\tilde{v}^{(t-1)}(\tilde{s}')
&=
\sum_{s' \in S}\delta(\tilde{s},\mathbf{a})(s')\cdot\tilde{v}^{(t-1)}(\repf(s')) \\
&=
\sum_{s' \in S}\delta(\tilde{s},\mathbf{a})(s')\cdot v^{(t-1)}(s').
\end{aligned}
\]
For reward queries, $\tilde{\mathcal{G}}$ and $\mathcal{G}$ also use the same
rewards at~$\tilde{s}$, which means that $\tilde Z_{\tilde s}^{(t)}$ and
$Z_{\tilde s}^{(t)}$ have the same entries, and thus
$\tilde{v}^{(t)}(\tilde{s})=v^{(t)}(\tilde{s})$.

Next, we compare the payoff matrices in the original game at the two
states.
Since $\repf(\pi(s'))=\repf(s')$ (Section~\ref{sec:counter-abs}), by applying the induction
hypothesis at $s'$ and $\pi(s')$, we have
$v^{(t-1)}(\pi(s'))=\tilde v^{(t-1)}(\repf(s'))=v^{(t-1)}(s')$
for every state $s'$ and every $\pi\in\Pi_H$.

Let $\pi \in \Pi_H$ be such that $\pi(s)=\tilde{s}$. Fix any joint action
profile~$\mathbf{a}$ that is enabled at~$s$, and let
$\tilde{\mathbf{a}}=\pi(\mathbf{a})$ be the corresponding joint action profile
from condition~\textup{(O1$'$)}. Since condition~\textup{(O1$'$)} holds at every state, applying it to $\pi$
and to $\pi^{-1}$ shows that $\pi$ matches each enabled joint action
at~$s$ with a unique one at $\tilde{s}=\pi(s)$.
By condition~\textup{(O1$'$)}, we have
$\delta(\tilde{s},\tilde{\mathbf{a}})(\pi(s'))=\delta(s,\mathbf{a})(s')$ for
every $s'\in S$, and as shown above $v^{(t-1)}(\pi(s'))=v^{(t-1)}(s')$,
which means that the expected values over the successor
states are equal. For reward queries, the rewards are also equal by
condition~\textup{(O2$'$)}, so the corresponding matrix entries are equal in all cases.
By condition~\textup{(O3)}, the two matrices $Z_s^{(t)}$ and $Z_{\tilde{s}}^{(t)}$
differ only in the order of their rows if $H\subseteq C$, or in the order of
their columns if $H\subseteq\bar{C}$. In either case, they have the same
minimax value.
This shows that
$\tilde{v}^{(t)}(\repf(s))=v^{(t)}(s)$, and this completes the induction.
If $\Phi$ is a finite-horizon query with step bound~$h$, then
$\mathrm{val}(\tilde{\mathcal{G}},C,\Phi)
=\tilde{v}^{(h)}(\repf(\bar{s}))
=v^{(h)}(\bar{s})
=\mathrm{val}(\mathcal{G},C,\Phi)$.
\qed
\end{proof}
\space
\section{Proof of Corollary~\ref{cor:quotient-unbounded}}\label{app:quotient-unbounded-proof}
\begin{proof}
For reachability probability queries, we have
$\tilde v^{(t)}(\repf(s))=v^{(t)}(s)$ for all $t\ge 0$ and $s\in S$ by
Theorem~\ref{thm:quotient}, and these iterates converge to the unbounded
reachability values~\cite{dp2021cssystems}, so
$\mathrm{val}(\mathcal G,C,\Phi_\infty)
=\lim_{t\to\infty}v^{(t)}(\bar s)
=\lim_{t\to\infty}\tilde v^{(t)}(\repf(\bar s))
=\mathrm{val}(\tilde{\mathcal G},C,\Phi_\infty)$.

For expected reachability reward queries, let $T$ and
$\tilde T=\{\repf(s):s\in T\}$ denote the target sets of $\mathcal G$ and
$\tilde{\mathcal G}$, respectively, where $s\in T$ if and only if
$\repf(s)\in\tilde T$ by condition~\textup{(O4)}. We make the target states
absorbing and set their state and action rewards to~$0$. Denote the resulting
games by $\mathcal G_T$ and $\tilde{\mathcal G}_{\tilde T}$, and let
$v_T^{(t)}$ and $\tilde v_{\tilde T}^{(t)}$ be their respective values for
the reward accumulated over the first $t$ steps. Value iteration computes these
values at iteration~$t$. Since $T$ is invariant under~$\Pi_H$,
$\tilde{\mathcal G}_{\tilde T}$ is the quotient of $\mathcal G_T$ and the
assumptions of Theorem~\ref{thm:quotient} still hold, so
$v_T^{(t)}(s)=\tilde v_{\tilde T}^{(t)}(\repf(s))$ for all $s$ and~$t$. If a path reaches~$T$, $\mathcal G_T$ and $\mathcal G$
accumulate the same reward before~$T$ is reached for the first time, and
$\mathcal G_T$ accumulates zero afterwards. If the path never reaches~$T$, its
reachability reward in~$\mathcal G$ is infinite~\cite{dp2021cssystems}. We show
that its total reward in~$\mathcal G_T$ is also infinite.

The original CSG has finitely many states and actions. Therefore, under the
positivity assumption, there is a constant $\eta>0$ such that $r_S(s)+r_A(s,\mathbf a)\geq\eta$ for
every reachable state $s\notin T$ and every enabled joint action~$\mathbf a$.
Outside~$T$, $\mathcal G_T$ has the same transitions and rewards as~$\mathcal G$,
so any path from~$\bar s$ that never reaches~$T$ accumulates at least $t\eta$
over its first~$t$ steps. Since $\eta>0$, its total reward in~$\mathcal G_T$
is infinite.

To show that the same bound~$\eta$ holds in~$\tilde{\mathcal G}_{\tilde T}$,
we first show that every reachable quotient state is the representative of a
reachable concrete state. Let $\pi\in\Pi_H$ map a
reachable state $s$ to $\repf(s)$. A quotient transition with positive
probability from $\repf(s)$ to $\tilde s'$ comes from a concrete successor $s'$ of
$\repf(s)$ with $\repf(s')=\tilde s'$. By~\textup{(O1$'$)}, $\pi^{-1}$ maps this
transition to a transition with positive probability from $s$ to
$\pi^{-1}(s')$, whose representative is also $\tilde s'$. The claim then follows
by induction on the length of the path. By conditions~\textup{(O1$'$)},
\textup{(O2$'$)} and~\textup{(O4)}, the bound~$\eta$ then holds at every
reachable quotient state outside the target set, and the argument
above also applies to $\tilde{\mathcal G}_{\tilde T}$.

Once $\mathcal G_T$ and $\tilde{\mathcal G}_{\tilde T}$ are restricted to their reachable states, the
rewards are nonnegative and both $C$ and $\bar C$ have finitely many actions.
As a result, $v_T^{(t)}$ and $\tilde v_{\tilde T}^{(t)}$ converge to the total
reward values of these games (Theorem~12 of~\cite{flesch2020positive}), so
$\mathrm{val}(\mathcal G,C,\Phi_\infty)
=\lim_{t\to\infty}v_T^{(t)}(\bar s)
=\lim_{t\to\infty}\tilde v_{\tilde T}^{(t)}(\repf(\bar s))
=\mathrm{val}(\tilde{\mathcal G},C,\Phi_\infty)$.

Note that by applying action orbit reduction to the quotient, as in
Section~\ref{sec:ao-on-quotient}, we only remove joint actions, and this
includes the case $\repf(s)=s$ where the quotient is the original game. By
Theorem~\ref{thm:soundness}, the values $\tilde v^{(t)}$ and
$\tilde v_{\tilde T}^{(t)}$ computed by value iteration do not change. Also,
the reduced game satisfies the bound~$\eta$, so its values are the
limits of the same sequences.
\qed
\end{proof}
\space
\section{Proof of Proposition~\ref{prop:succagg}}\label{app:succagg-proof}

\begin{proof}
Let $\tilde{s}$ be a representative state and let $\mathbf{a}\in A(\tilde{s})$ be
an enabled joint action. Note that under our assumptions, the probabilistic
updates of the players in~$H$ are independent and change only the local
variables of the player to which they belong. In order to compute the successor
probabilities, we first group the players in~$H$ according to their local state
tuple in~$\tilde{s}$ and the type of their selected action in~$\mathbf{a}$.
Within each class, the players also have the same distribution over successor
local state tuples, and as a result the vector of successor counts for that
class follows a multinomial distribution. Furthermore, since the updates of
players in different classes are independent, the probability of a tuple of
counts for the classes is the product of the multinomial probabilities of each
class. Each concrete outcome of the players in~$H$ has a unique tuple of counts
for the classes, and when we sum these products over all tuples that have the
same total counts for~$H$, each concrete outcome with those total counts is
counted once.

Moreover, $\repf$ is defined by sorting the local state tuples of the players
in~$H$ (Section~\ref{sec:counter-abs}), while the successor values of the shared
variables and of the variables of the players outside~$H$ are already determined
by $\tilde{s}$ and $\mathbf{a}$. This means that two concrete outcomes are
mapped to the same representative successor if and only if they have the same
total counts of local state tuples for the players in~$H$, and therefore we
obtain the same quotient transition probabilities as in the explicit
construction.
\qed
\end{proof}
\space
\section{Successor Aggregation}\label{app:succagg-example}
\subsection{Implementation Conditions}
The procedure \textsc{Aggregate} in Algorithm~\ref{alg:construction} attempts
successor aggregation when both counter abstraction and successor aggregation
are enabled. We require the reduction to use a single set of orbit players~$H$ (with $|H|\ge 2$),
and each player in~$H$ to have one local variable.

Moreover, each module must be assigned to a player, with at most one module
per player. The local variables of the orbit players must have the same bounds,
with each variable declared in that player's module. For a given state $\tilde{s}$
and joint action $\mathbf{a}$, each player in~$H$ must have
a selected command whose updates modify at most its own local variable. For players outside~$H$, we require each selected command to have a single
deterministic update that does not change the local variables of the players
in~$H$. In addition, the selected commands cannot depend on the updated values
of other variables~\cite{dp2020prismgames}.

We first consider the binary case, where the local variables take values in
$\{0,1\}$. Each selected command of a player in~$H$ either does not modify its
variable, or changes its value (from $0$ to~$1$ or from $1$ to~$0$) with
probability~$p$ and leaves it unchanged with probability~$1-p$. Among the
players whose commands can change their value, we require those with the same
current local value to have the same probability~$p$, as in the example below.

If the selected commands do not match this binary pattern (for example, when the
local variables have a larger integer range or a command has more than two
probabilistic outcomes), we check a second pattern that groups players only by
their current local value. Here, all players with the same current local value
must have the same successor distribution, even when their selected actions have
different types, which is stronger than the condition in
Proposition~\ref{prop:succagg}. The fact that their distributions agree is what
allows us to combine classes with different action types. In both cases, we
compare the evaluated probabilities to check if they are equal.

\subsection{Example}
\begin{figure}[!t]
\centering
\begin{tikzpicture}[
  x=1cm, y=1cm,
  >={Stealth[length=1.8mm,width=1.3mm]},
  src/.style={draw=cBlockLine, rounded corners=2pt, align=center, inner sep=2.5pt,
              fill=cBlockFill!75, font=\scriptsize, minimum width=19.5mm},
  conc/.style={draw=cActiveLine!80, rounded corners=2pt, align=center, inner sep=1.8pt,
              fill=cActiveFill!55, font=\scriptsize, minimum width=22mm, minimum height=5.4mm},
  conchi/.style={draw=cActiveLine, line width=0.7pt, rounded corners=2pt, align=center, inner sep=1.8pt,
              fill=cActiveFill, font=\scriptsize, minimum width=22mm, minimum height=5.4mm},
  agg/.style={draw=cBlockLine!80, rounded corners=2pt, align=center, inner sep=2pt,
              fill=cBlockFill!55, font=\scriptsize, text width=20mm},
  agghi/.style={draw=cBlockLine, line width=0.7pt, rounded corners=2pt, align=center, inner sep=2pt,
              fill=cBlockFill!95, font=\scriptsize, text width=20mm},
  cbox/.style={draw=cCheckLine, dashed, rounded corners=3pt, inner sep=3.2pt, fill=cCheckFill!35},
]

\begin{scope}
  \node[font=\footnotesize, anchor=south] at (4.10, 4.18)
    {\textbf{(a) \textsc{ExplicitSuccessors}} ($2^4=16$ concrete outcomes)};

  \node[src] (srca) at (0.98, 1.68)
    {$\tilde{s}\!:\,\{0{:}4,\,1{:}0\}$\\[-0.5pt]{\tiny joint action $\mathbf{a}$}};

  \node[conc]   (c4) at (3.78, 3.36) {$(1,1,1,1)$};
  \node[conc]   (c3) at (3.78, 2.52) {$(1,1,1,0),\dots$};
  \node[conchi] (c2) at (3.78, 1.68) {$(1,1,0,0),\dots$};
  \node[conc]   (c1) at (3.78, 0.84) {$(1,0,0,0),\dots$};
  \node[conc]   (c0) at (3.78, 0.00) {$(0,0,0,0)$};
  \begin{pgfonlayer}{background}
    \node[cbox, fit=(c4)(c0)] (cgrp) {};
  \end{pgfonlayer}
  \node[font=\tiny, text=black!65, anchor=base] at (3.78, 3.84) {concrete outcomes};

  \node[agg]   (na4) at (7.12, 3.36) {{\tiny $\{0{:}0,\,1{:}4\}$}\\[1.5pt]{\scriptsize $p^4$}};
  \node[agg]   (na3) at (7.12, 2.52) {{\tiny $\{0{:}1,\,1{:}3\}$}\\[1.5pt]{\scriptsize $4p^3(1{-}p)$}};
  \node[agghi] (na2) at (7.12, 1.68) {{\tiny $\{0{:}2,\,1{:}2\}$}\\[1.5pt]{\scriptsize $6p^2(1{-}p)^2$}};
  \node[agg]   (na1) at (7.12, 0.84) {{\tiny $\{0{:}3,\,1{:}1\}$}\\[1.5pt]{\scriptsize $4p(1{-}p)^3$}};
  \node[agg]   (na0) at (7.12, 0.00) {{\tiny $\{0{:}4,\,1{:}0\}$}\\[1.5pt]{\scriptsize $(1{-}p)^4$}};
  \node[font=\tiny, text=black!65, anchor=base] at (7.12, 3.84) {representatives $\tilde{s}'$};

  \foreach \target in {c4,c3,c1,c0} {
    \draw[->, cActiveLine!85, semithick] (srca.east) -- (\target.west);
  }
  \draw[->, cActiveLine, thick] (srca.east) -- (c2.west);

  \node[font=\tiny, text=black!65, anchor=base] at (5.45, 3.84) {$\repf$};
  \draw[->, cBlockLine!75, semithick] (c4.east) -- node[above, font=\scriptsize, text=black!75, inner sep=1.2pt] {$\times 1$} (na4.west);
  \draw[->, cBlockLine!75, semithick] (c3.east) -- node[above, font=\scriptsize, text=black!75, inner sep=1.2pt] {$\times 4$} (na3.west);
  \draw[->, cBlockLine, thick]        (c2.east) -- node[above, font=\scriptsize\bfseries, text=cBlockLine!85!black, inner sep=1.2pt] {$\times 6$} (na2.west);
  \draw[->, cBlockLine!75, semithick] (c1.east) -- node[above, font=\scriptsize, text=black!75, inner sep=1.2pt] {$\times 4$} (na1.west);
  \draw[->, cBlockLine!75, semithick] (c0.east) -- node[above, font=\scriptsize, text=black!75, inner sep=1.2pt] {$\times 1$} (na0.west);
\end{scope}

\begin{scope}[yshift=-5.15cm]
  \node[font=\footnotesize, anchor=south] at (4.10, 3.94)
    {\textbf{(b) \textsc{Aggregate}} ($4+1=5$ counts directly)};

  \node[src] (srcb) at (0.98, 1.68)
    {$\tilde{s}\!:\,\{0{:}4,\,1{:}0\}$\\[-0.5pt]{\tiny joint action $\mathbf{a}$}};

  \node[agg]   (ag4) at (7.12, 3.36) {{\tiny $\{0{:}0,\,1{:}4\}$}\\[1.5pt]{\scriptsize $p^4$}};
  \node[agg]   (ag3) at (7.12, 2.52) {{\tiny $\{0{:}1,\,1{:}3\}$}\\[1.5pt]{\scriptsize $4p^3(1{-}p)$}};
  \node[agghi] (ag2) at (7.12, 1.68) {{\tiny $\{0{:}2,\,1{:}2\}$}\\[1.5pt]{\scriptsize $6p^2(1{-}p)^2$}};
  \node[agg]   (ag1) at (7.12, 0.84) {{\tiny $\{0{:}3,\,1{:}1\}$}\\[1.5pt]{\scriptsize $4p(1{-}p)^3$}};
  \node[agg]   (ag0) at (7.12, 0.00) {{\tiny $\{0{:}4,\,1{:}0\}$}\\[1.5pt]{\scriptsize $(1{-}p)^4$}};

  \draw[->, cStopLine!80, semithick] (srcb.east) -- node[pos=0.76, fill=white, font=\tiny, text=cStopLine!85!black, inner sep=1pt] {$\tbinom{4}{4}$} (ag4.west);
  \draw[->, cStopLine!80, semithick] (srcb.east) -- node[pos=0.76, fill=white, font=\tiny, text=cStopLine!85!black, inner sep=1pt] {$\tbinom{4}{3}$} (ag3.west);
  \draw[->, cStopLine, thick]        (srcb.east) -- node[pos=0.52, fill=cStopFill!85, draw=cStopLine!75, rounded corners=1.5pt, font=\scriptsize, text=cStopLine!80!black, inner sep=1.8pt] {binomial $\tbinom{4}{2}$} (ag2.west);
  \draw[->, cStopLine!80, semithick] (srcb.east) -- node[pos=0.76, fill=white, font=\tiny, text=cStopLine!85!black, inner sep=1pt] {$\tbinom{4}{1}$} (ag1.west);
  \draw[->, cStopLine!80, semithick] (srcb.east) -- node[pos=0.76, fill=white, font=\tiny, text=cStopLine!85!black, inner sep=1pt] {$\tbinom{4}{0}$} (ag0.west);
\end{scope}

\end{tikzpicture}
\caption{Successor aggregation for four players with local value~$0$.}
\label{fig:succagg}
\end{figure}
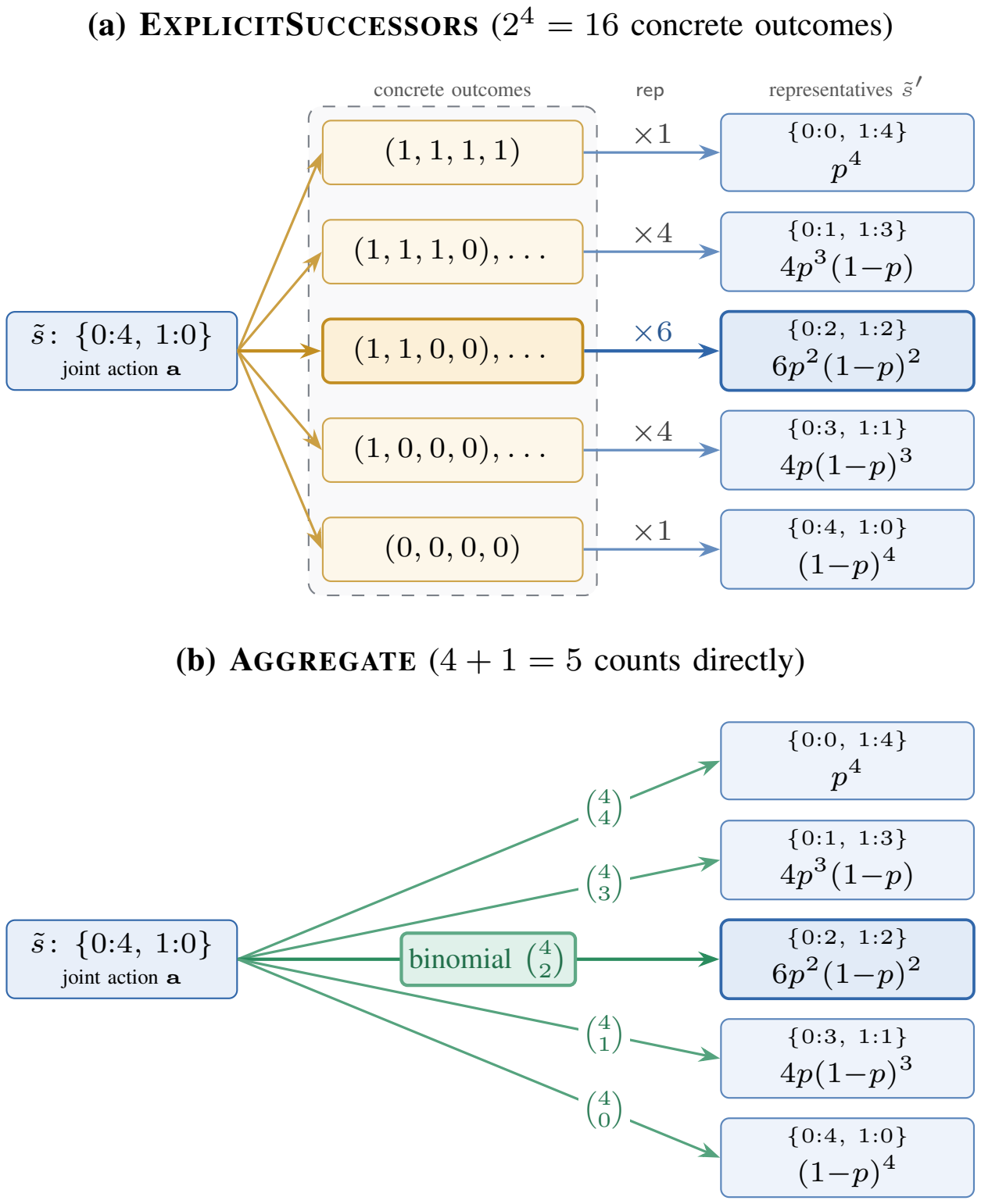

In Figure~\ref{fig:succagg}, we show the case where all four players in~$H$
currently have value~$0$, and under the selected joint action~$\mathbf{a}$ each
of them independently changes its value to~$1$ with probability~$p$. In~(a),
\textsc{ExplicitSuccessors} enumerates all $2^4=16$ concrete outcomes and maps
them to the five representative successors; for example, six concrete outcomes
are mapped to $\{0{:}2,\,1{:}2\}$, each with probability $p^2(1-p)^2$, so their
sum is $6p^2(1-p)^2$. On the other hand, in~(b), \textsc{Aggregate} computes
these probabilities directly from the binomial counts.

When a state has players with both values $0$ and~$1$, we combine the binomial
counts for the two directions in the same way (Appendix~\ref{app:succagg-proof}).
For example, if one player has value~$0$ and another has value~$1$, and each
changes its value independently with probability~$0.9$, then $\{0{:}1,\,1{:}1\}$
is reached either when both values change or when neither changes, with
probability $0.9^2+0.1^2=0.82$.
\space
\section{Syntactic Checks and Validation Modes}\label{app:check-examples}

In this appendix, we describe the syntactic checks of
Section~\ref{sec:tool-support} in more detail. The candidate sets of orbit
players are specified using the system property \texttt{prism.csg.orbits}.

\subsection{Structural Checks}
When counter abstraction is enabled, we verify that the orbit players declare
corresponding local variables with the same types and ranges, so that permuted
values remain within range.

We also determine which modules have commands that assign each global
variable, after removing commands whose guards are the literal \texttt{false}
after constant substitution. A set of players fails this check if a global
variable is assigned in more than one module and at least one of these modules
belongs to a player in that set, since exchanging two players may change which
value is stored.

We check the expressions in each orbit player's commands for reads of another
player's local variable within the same set. Strict mode rejects all such
dependencies, while Default and Relaxed allow reads that appear in symmetric
expressions (such as a sum over the players' variables).

For each action type, the corresponding commands of the orbit players must
synchronise with the same set of external players once the orbit players' own
action labels are mapped to their action types. Otherwise, permuting the orbit
players may change which other modules react to their commands and violate
transition invariance~\textup{(O1)}. Note that we apply the synchronisation
check to the whole set~$H$, while condition~\textup{(O1)} requires transition
invariance only within the player groups at each reachable state. As a result,
a set of players which is symmetric over all reachable states may still fail
a structural check.

\subsection{Command Symmetry}
The command symmetry check exchanges each pair of orbit players in a set and
compares the corresponding commands. We exchange their local variables by their position in
the block of local variables and their action labels by their action type. We
then compare the exchanged commands of one player with the commands of the
other, and the selected commands of each other module before and after the
exchange. Since command priority is applied separately in each module, we keep
the commands grouped by module in these comparisons.

For this comparison, we replace constants by their values and formulas by their
definitions, and remove commands whose guards are the literal \texttt{false}
after constant substitution. Moreover, we ignore the order of commands and
update branches. For commutative operators, we ignore the order of operands as
well, as long as changing it cannot affect the result or cause an evaluation
error. Note that since this comparison is syntactic, two guards which are
equivalent but written differently may not match.

When counter abstraction is enabled for orbit players with local variables, we
compare every action type used in the remaining commands of either player, and
we also check the other modules under the exchange, even if neither player has
a remaining command, since the state quotient identifies states which differ by
a permutation of the local variables. On the other hand, when counter
abstraction is disabled, we only compare the action types for which both
players have a remaining command, and in the other modules we remove commands
which use a label of either player whose type is outside this common set. This
is because, in Definition~\ref{def:localgroup}, players in the same player
group have the same enabled action types at each state.

\subsection{Property Checks and Validation Modes}
After construction, we choose a representative player for each set of orbit
players and exchange this player with each of the other players in the set.
We compare the expanded query expression before and after each exchange and
do the same for the collection of entries in each reward structure used in the
query.

In all three validation modes (Section~\ref{sec:experiments}), if a set of
players fails a structural check, we check whether smaller subsets of these
players pass. If a structural or property check still fails, Default mode
restricts or disables the reduction, while Relaxed and Strict reject the
query. In Default mode, we construct the model again if a failed property
check changes the sets of players used for the reduction.

In Table~\ref{tab:applicability}, for \texttt{user-centric} (with
\texttt{requester1}, \texttt{requester2} and \texttt{requester3}), Strict mode
rejects the query at the dependency check before the synchronisation check,
because a command reads a local variable of another requester. For
\texttt{medium\_access3}, the structural checks pass, and exchanging players~2
and~3 leaves the expanded query expression and the collection of entries in both
queried reward structures unchanged, which allows the set of players to be
accepted in all three modes.
\space
\section{Evaluation Models}\label{app:setup-details}

In this appendix, we describe the models and queries used in the evaluation of
Section~\ref{sec:exp-setup} (Table~\ref{tab:eval-models}) in more detail, and
conclude by verifying the symmetry assumptions for the scaled Aloha backoff
model (E10).

\smallskip\noindent\textbf{Stateless resource selection (E1).}
This synthetic model has a single state in which the players have no local
variables. At each step, the coalition players choose one of five shared action
types, each transition is a self-loop, and the reward depends on the chosen
action types.

\smallskip\noindent\textbf{Grid patrol (E2).}
This model is motivated by patrolling security games and pursuit-evasion
scenarios~\cite{basilico2011automatedabstractions,chung2011survey}. Similar to
E1, the defenders have no local state. However, this model has multiple global
states induced by the movement of the intruder on a $5{\times}5$ grid. This benchmark uses
cumulative rewards over $h=10$ steps for scanning the intruder's current quadrant, whereas the
running example of Section~\ref{sec:example} uses probabilistic detection after
the intruder moves and a bounded reachability query.

\smallskip\noindent\textbf{Binary consensus (E3).}
In this model, which is motivated by consensus problems in multi-agent
systems~\cite{olfati2007consensus}, each of the $k$ players is assigned a
binary local variable and chooses between a toggle action and a stay action.
The toggle action changes the variable with probability $p_\mathrm{lo}=0.9$ or
$p_\mathrm{hi}=0.6$, depending on a shared binary variable, while the stay
action leaves it unchanged. The adversary sets this variable for the next step
by choosing the action \texttt{lo} or \texttt{hi}. The bounded query
($k=2,\ldots,20$) maximises the probability of reaching a state where all $k$
local variables are 1 within $h=3$ steps, while the unbounded query
($k=2,\ldots,8$) minimises the expected number of steps until such a state is
reached (with reward~$1$ per step).

\smallskip\noindent\textbf{SIS infection (E4).}
This benchmark is inspired by the susceptible-infected-susceptible
model~\cite{pastor2015epidemic}. Each player has a binary local variable that
indicates whether it is infected; initially, one player is infected. When the
shared binary variable has value
$j\in\{0,1\}$, a healthy player becomes infected with probability $\beta_j$,
and an infected player recovers with probability $\gamma_j$ ($\beta_0=0.2$,
$\beta_1=0.6$, $\gamma_0=0.5$, $\gamma_1=0.1$); the adversary chooses the value
of this variable for the next step. The query maximises the probability that
all coalition players are healthy within $h=3$ steps.

\smallskip\noindent\textbf{PRISM-games models (E5).}
Here we consider five models from the PRISM-games distribution, each with two
or three orbit players. We use a bounded reward query for \texttt{rps3}, an
unbounded reachability probability query for \texttt{aloha\_backoff3},
nonzero-sum equilibrium queries over bounded rewards (\texttt{medium\_access3})
and bounded reachability probabilities (\texttt{medium\_access\_count3}), and
an $\mathrm{F^c}$ reward query~\cite{dp2012competitive} for
\texttt{user-centric}. Specifically, we check property~3 for \texttt{rps3},
property~4 for \texttt{aloha\_backoff3}, and property~1 for each of the other
three models.

\smallskip\noindent\textbf{Grid patrol variant (E6).}
In this variant of E2, two defenders, instead of using scan actions which
target a specific quadrant, can only use an alternative scan action which
covers the whole grid and gives a lower reward.

\smallskip\noindent\textbf{Public good game (E7).}
We consider a scalable version of \texttt{public\_good\_game2} from the
PRISM-games models~\cite{dp2020prismgames}. Over $k_{\max}=3$ rounds, $k$
coalition players (with initial capital $e_{\mathit{init}}=2$ and maximum
$e_{\max}=2$) choose one of five contribution levels for a common pot, and the
adversary selects a low or high multiplier ($f_{\mathrm{lo}}=1.5$ or
$f_{\mathrm{hi}}=2.5$). The query maximises the expected total capital of the
coalition at the end of the third round; we use a cumulative reward query with
a bound of $h=5$ steps.

\smallskip\noindent\textbf{Two-group consensus (E8).}
Here we place two structurally distinct sets of orbit players in a single
coalition, where the sets have sizes $k_A$ and $k_B$. We denote the instances
by $k_A{\times}k_B$. The first and second sets have 2 actions (up/stay) and 3
actions (up/down/stay), respectively. We evaluate the same bounded ($h=3$) and
unbounded queries as for E3, where the target is reached when every player in
both sets has local state~1.

\smallskip\noindent\textbf{Multi-user jamming (E9).}
This model is based on the \texttt{jamming} PRISM-games case
study~\cite{knps2018qest}. In each round, $k$ symmetric users choose one of
four channels, a single adversarial jammer makes one channel unavailable, and
channel availability depends on a stochastic evolution over a horizon of 10
steps.

\smallskip\noindent\textbf{Aloha backoff (E10).}
This experiment extends the existing \texttt{aloha\_backoff3} case
study~\cite{knps2019fm} to $n=k+1$ players. The module of user~1 is kept
unchanged, with renamed copies for users $2,\ldots,n$ and the three shared
formulas extended to all users. For $n=3$, this gives the original
\texttt{aloha\_backoff3} model. The coalition $H=\{2,\ldots,n\}$ tries to send
all its packets by the deadline $D=10$, with user~1 as its adversary; we set
the limit on the collision counter to $\texttt{bcmax}=2$, the success
probability for a single transmitter to $q=0.9$, and increase $k$ from~2 to~6.
We use the query
$\langle\!\langle H\rangle\!\rangle\,\mathrm{P}_{\max=?}[\mathrm{F}\,\mathit{done}]$,
where $\mathit{done}$ holds when $\bigwedge_{i=2}^{n}(s_i=3)\land t\le D$
($s_i=3$ means user~$i$ has sent its packet). In this model, time is measured
by the clock~$t$, which is updated by the timer when \texttt{tick} holds. This
is why we include the deadline in the target condition and use an unbounded
reachability query. We compare the unmodified version of PRISM-games 3.2.4,
\NoRed{}, counter abstraction alone, and counter abstraction with action orbit
reduction. Note that we do not use successor aggregation here, because each
user has five local variables whereas our implementation requires a single
local variable per orbit player (Section~\ref{sec:tool-support}).

\smallskip\noindent\textbf{Aloha backoff symmetry.}
Since the commands read local variables of other
orbit players, we show directly that the assumptions of
Theorem~\ref{thm:quotient} and Corollary~\ref{cor:quotient-unbounded} hold.
For any instance generated with these parameters and $n\ge2$, we permute the
users in~$H$ together with their five local variables, while leaving user~1 and
the clock~$t$ unchanged. The fact that corresponding variables have the same
domains and initial values means that this permutation is well defined and
leaves the initial state unchanged. Furthermore, \texttt{tick} and the number
of users trying to transmit, on which the shared formula \texttt{rn} depends,
remain unchanged. The modules are renamed copies, so enabled
actions, including idle, have unique counterparts of the same type at the permuted state, with
corresponding updates and equal branch probabilities. The enabled commands
and updates of user~1 and the timer are also unchanged. This means that
permuting the state and joint action permutes the successor distribution, so
condition~\textup{(O1$'$)} holds. Since the initial state is unchanged, the
reachable states are closed under these permutations.

Moreover, permuting the users in~$H$ does not change whether all of them have
reached $s_i=3$ or the value of~$t$, so $\mathit{done}$ satisfies target
symmetry~\textup{(O4)}. Since $H$ is the coalition and the query does not use
rewards, conditions~\textup{(O2$'$)} and~\textup{(O3)} also hold, and
Theorem~\ref{thm:quotient} and Corollary~\ref{cor:quotient-unbounded} show that
the quotient CSG has the same reachability probability. Finally, for CA+AO we
apply action orbit reduction to the quotient CSG as in
Section~\ref{sec:ao-on-quotient}, where we group the users in~$H$ according to
their local state tuple and enabled action types.

\space
\section{Detailed Experimental Results}\label{app:detailed}

We first summarise the validity of our results and then show the detailed
measurements for the three research questions in Section~\ref{sec:experiments}.
In the final subsection, we present the additional experiments with larger
resource limits.

All times are in seconds. In the tables, unless stated otherwise, Constr., MC
and Total denote the median construction, model checking and total times over
the completed executions, Attempts shows the numbers of completed and attempted
executions, and Full refers to the unreduced model built by \Unmod{} and
\NoRed{} (shown whenever at least one of the two completes). Throughout this
appendix, \Unmod{} denotes the unmodified PRISM-games 3.2.4 release, \NoRed{}
denotes our implementation with CA, AO and SA disabled, and each reduced
configuration is named by the techniques enabled, i.e.\ CA, AO and SA as in
Section~\ref{sec:experiments}. We report memory usage in mebibytes (MiB) as the
peak resident set size (RSS), which is the maximum physical memory used by the
whole process and can therefore exceed the limit set for the Java heap alone.
In the main experiments, attempts that exceed the time or memory limits are
marked \emph{TO} (timeout ${>}300$\,s) or \emph{OOM} (out of memory, 1\,GB
heap).

\subsection{Validity of the Results}\label{app:validity}
In Table~\ref{tab:validity}, we summarise the outcomes for each experiment
against \Unmod{} and \NoRed{}.

Against \Unmod{} and \NoRed{}, the 55 and 51 configurations in \emph{Reduced
only} correspond to 41 and 37 distinct model instances, respectively, since E3
and E4 evaluate both CA+AO+SA and CA+AO on the same instances and E8 is
evaluated for both bounded reachability and unbounded reward queries. Six of the
comparisons in E5 use the nonzero-sum equilibrium queries on
\texttt{medium\_access3} and \texttt{medium\_access\_count3}, and one uses
\texttt{user-centric} in Default mode (where the reduction is disabled, so both
construct the same model). Note also that E7 is counted once (in Relaxed mode;
see Table~\ref{tab:e5-detail}), E10 with $n=3$ is \texttt{aloha\_backoff3} from
E5, and the ablations and the checks with an 8\,GB heap (Appendices~\ref{app:e3-ablation}
and~\ref{app:resource-limits}) are reported separately.

\subsection{Scalability (RQ1)}\label{app:scalability}

\subsubsection{Action Orbit Reduction (E1, E2 and E9)}
In the stateless resource selection, grid patrol and multi-user jamming models,
the orbit players have no local variables. In Tables~\ref{tab:e1-detail},
\ref{tab:e2-detail} and~\ref{tab:e9-detail}, we show the measurements with and
without action orbit reduction. Figure~\ref{fig:rq1-build} shows the
construction time, model checking time and peak memory for E1 and E2.

On E1 when $k=7$, the median total runtime is 90.61\,s for \Unmod{},
1.754\,s for \NoRed{} and 0.116\,s with AO. Here, AO is $781.2\times$ faster
than \Unmod{}, which combines the $15.1\times$ speedup over \NoRed{} with the
code changes shared by \NoRed{} and AO (Section~\ref{sec:exp-setup}).
For E9 with $k=4$, the full model has $2.4\times10^6$ transitions.

\onecolumn
\begingroup
\setlength{\multicolsep}{.5\baselineskip}
\setlength{\intextsep}{.65\baselineskip}
\raggedcolumns

\begin{table}[H]
\centering
\caption{Validity of the results against Unmodified and No reduction.}
\label{tab:validity}
\setlength{\tabcolsep}{5pt}
{\footnotesize
\maxsizebox{\linewidth}{!}{
\begin{tabular}{@{}llr crr crr r@{}}
\toprule
 &  &  & \multicolumn{3}{c}{Unmodified} & \multicolumn{3}{c}{No reduction} &  \\
\cmidrule(lr){4-6}\cmidrule(lr){7-9}
Exp. & Model(s) & Configs. & Agree & Reduced only & Both fail & Agree & Reduced only & Both fail & Rejected \\
\midrule
E1 & Stateless selection & 14 & 6/6 & 8 & 0 & 6/6 & 8 & 0 & 0 \\
E2 & Grid patrol & 8 & 3/3 & 5 & 0 & 5/5 & 3 & 0 & 0 \\
E6 & Restricted grid patrol & 6 & 3/3 & 3 & 0 & 5/5 & 1 & 0 & 0 \\
E3a & Consensus (CA+AO+SA) & 19 & 7/7 & 12 & 0 & 7/7 & 12 & 0 & 0 \\
E3b & Consensus (CA+AO) & 19 & 7/7 & 7 & 5 & 7/7 & 7 & 5 & 0 \\
E3 & Consensus: unbounded rew. & 7 & 7/7 & 0 & 0 & 7/7 & 0 & 0 & 0 \\
E4a & SIS (CA+AO+SA) & 8 & 5/5 & 3 & 0 & 5/5 & 3 & 0 & 0 \\
E4b & SIS (CA+AO) & 8 & 5/5 & 3 & 0 & 5/5 & 3 & 0 & 0 \\
E5a & PRISM-games: Default & 5 & 5/5 & 0 & 0 & 5/5 & 0 & 0 & 0 \\
E5b & PRISM-games: Relaxed & 5 & 4/4 & 0 & 0 & 4/4 & 0 & 0 & 1 \\
E5c & PRISM-games: Strict & 5 & 3/3 & 0 & 0 & 3/3 & 0 & 0 & 2 \\
E7 & Public good: Relaxed & 3 & 3/3 & 0 & 0 & 3/3 & 0 & 0 & 0 \\
E8 & Two-group consensus & 6 & 2/2 & 4 & 0 & 2/2 & 4 & 0 & 0 \\
E8 & Two-group: unbounded rew. & 6 & 2/2 & 4 & 0 & 2/2 & 4 & 0 & 0 \\
E9 & Multi-user jamming & 7 & 3/3 & 4 & 0 & 3/3 & 4 & 0 & 0 \\
E10 & Aloha (CA+AO) & 5 & 2/2 & 2 & 1 & 2/2 & 2 & 1 & 0 \\
\midrule
\textbf{Total} &  & \textbf{131} & \textbf{67/67} & \textbf{55} & \textbf{6} & \textbf{71/71} & \textbf{51} & \textbf{6} & \textbf{3} \\
\bottomrule
\end{tabular}
\space
}
}\par\smallskip
{\footnotesize \emph{Agree} ($x/y$): results within $10^{-6}$ out of $y$ configurations where both complete. Failures in \emph{Reduced only} and \emph{Both fail} are timeouts or out-of-memory errors; rejections by the symmetry checks are reported separately in \emph{Rejected} (identical in both comparisons). \emph{Unmodified only}: 0; \emph{No reduction only}: 0.}
\end{table}

\begin{table}[H]
\centering
\caption{E1: Stateless resource selection ($m{=}5$, single state, result $= 4k$).}\label{tab:e1-detail}
\setlength{\tabcolsep}{3.5pt}
{\footnotesize
\maxsizebox{\linewidth}{!}{\begin{tabular}{@{}r rr rrr rrr rrr r@{}}
\toprule
 & \multicolumn{2}{c}{Choices} & \multicolumn{3}{c}{Unmodified} & \multicolumn{3}{c}{No reduction} & \multicolumn{3}{c}{AO} &  \\
\cmidrule(lr){2-3}\cmidrule(lr){4-6}\cmidrule(lr){7-9}\cmidrule(lr){10-12}
$k$ & Full & Reduced & Constr. & MC & RSS & Constr. & MC & RSS & Constr. & MC & RSS & Result \\
\midrule
2 & 25 & 15 & 0.021 & 0.010 & 106 & 0.022 & 0.012 & 107 & 0.045 & 0.010 & 111 & 8 \\
3 & 125 & 35 & 0.028 & 0.014 & 109 & 0.026 & 0.016 & 109 & 0.049 & 0.011 & 112 & 12 \\
4 & 625 & 70 & 0.058 & 0.032 & 112 & 0.044 & 0.031 & 110 & 0.054 & 0.012 & 112 & 16 \\
5 & 3{,}125 & 126 & 0.242 & 0.061 & 122 & 0.106 & 0.070 & 124 & 0.065 & 0.017 & 115 & 20 \\
6 & 15{,}625 & 210 & 4.557 & 0.156 & 204 & 0.254 & 0.173 & 204 & 0.073 & 0.022 & 116 & 24 \\
7 & 78{,}125 & 330 & 89.68 & 0.936 & 785 & 0.737 & 1.014 & 733 & 0.084 & 0.032 & 115 & 28 \\
8 & - & 495 & \multicolumn{3}{c}{\emph{TO}} & \multicolumn{3}{c}{\emph{OOM}} & 0.095 & 0.037 & 116 & 32 \\
9 & - & 715 & \multicolumn{3}{c}{\emph{OOM}} & \multicolumn{3}{c}{\emph{OOM}} & 0.115 & 0.034 & 126 & 36 \\
10 & - & 1{,}001 & \multicolumn{3}{c}{\emph{OOM}} & \multicolumn{3}{c}{\emph{OOM}} & 0.133 & 0.037 & 128 & 40 \\
11 & - & 1{,}365 & \multicolumn{3}{c}{\emph{OOM}} & \multicolumn{3}{c}{\emph{OOM}} & 0.159 & 0.052 & 128 & 44 \\
12 & - & 1{,}820 & \multicolumn{3}{c}{\emph{OOM}} & \multicolumn{3}{c}{\emph{OOM}} & 0.190 & 0.056 & 147 & 48 \\
13 & - & 2{,}380 & \multicolumn{3}{c}{\emph{OOM}} & \multicolumn{3}{c}{\emph{OOM}} & 0.209 & 0.076 & 169 & 52 \\
14 & - & 3{,}060 & \multicolumn{3}{c}{\emph{OOM}} & \multicolumn{3}{c}{\emph{OOM}} & 0.240 & 0.093 & 192 & 56 \\
15 & - & 3{,}876 & \multicolumn{3}{c}{\emph{OOM}} & \multicolumn{3}{c}{\emph{OOM}} & 0.290 & 0.105 & 201 & 60 \\
\bottomrule
\end{tabular}
}
\space
}
\end{table}

\begin{table}[H]
\centering
\caption{E2: Grid patrol ($5{\times}5$ grid, $h{=}10$, 25 states for all $k$).}\label{tab:e2-detail}
\setlength{\tabcolsep}{3.5pt}
{\footnotesize
\maxsizebox{\linewidth}{!}{\begin{tabular}{@{}r rr rrr rrr rrr r@{}}
\toprule
 & \multicolumn{2}{c}{Choices} & \multicolumn{3}{c}{Unmodified} & \multicolumn{3}{c}{No reduction} & \multicolumn{3}{c}{AO} &  \\
\cmidrule(lr){2-3}\cmidrule(lr){4-6}\cmidrule(lr){7-9}\cmidrule(lr){10-12}
$k$ & Full & Reduced & Constr. & MC & RSS & Constr. & MC & RSS & Constr. & MC & RSS & Result \\
\midrule
2 & 2{,}625 & 1{,}575 & 0.073 & 0.222 & 150 & 0.069 & 0.099 & 143 & 0.089 & 0.066 & 120 & 20 \\
3 & 13{,}125 & 3{,}675 & 0.237 & 1.749 & 202 & 0.159 & 0.279 & 195 & 0.124 & 0.108 & 140 & 30 \\
4 & 65{,}625 & 7{,}350 & 1.925 & 36.98 & 309 & 0.502 & 0.945 & 315 & 0.162 & 0.186 & 182 & 40 \\
5 & 328{,}125 & 13{,}230 & \multicolumn{3}{c}{\emph{TO}} & 1.697 & 4.926 & 582 & 0.230 & 0.299 & 201 & 50 \\
6 & 1{,}640{,}625 & 22{,}050 & \multicolumn{3}{c}{\emph{TO}} & 9.439 & 57.45 & 1{,}185 & 0.309 & 0.509 & 226 & 60 \\
7 & - & 34{,}650 & \multicolumn{3}{c}{\emph{TO}} & \multicolumn{3}{c}{\emph{OOM}} & 0.406 & 0.647 & 268 & 70 \\
8 & - & 51{,}975 & \multicolumn{3}{c}{\emph{OOM}} & \multicolumn{3}{c}{\emph{OOM}} & 0.564 & 0.884 & 310 & 80 \\
9 & - & 75{,}075 & \multicolumn{3}{c}{\emph{OOM}} & \multicolumn{3}{c}{\emph{OOM}} & 0.780 & 1.154 & 364 & 90 \\
\bottomrule
\end{tabular}
}
\space
}
\end{table}

\begin{table}[H]
\centering
\caption{E9: Multi-user jamming (4 channels, $h{=}10$, 177 states for all $k$).}\label{tab:e9-detail}
\setlength{\tabcolsep}{3.5pt}
{\footnotesize
\maxsizebox{\linewidth}{!}{\begin{tabular}{@{}r rr rrr rrr rrr r@{}}
\toprule
 & \multicolumn{2}{c}{Choices} & \multicolumn{3}{c}{Unmodified} & \multicolumn{3}{c}{No reduction} & \multicolumn{3}{c}{AO} &  \\
\cmidrule(lr){2-3}\cmidrule(lr){4-6}\cmidrule(lr){7-9}\cmidrule(lr){10-12}
$k$ & Full & Reduced & Constr. & MC & RSS & Constr. & MC & RSS & Constr. & MC & RSS & Result \\
\midrule
2 & 9{,}312 & 5{,}832 & 0.269 & 0.199 & 219 & 0.241 & 0.204 & 219 & 0.240 & 0.145 & 195 & 7.481 \\
3 & 37{,}152 & 11{,}632 & 1.109 & 0.617 & 393 & 0.598 & 0.661 & 489 & 0.338 & 0.394 & 259 & 11.221 \\
4 & 148{,}512 & 20{,}332 & 17.98 & 2.389 & 696 & 2.550 & 2.355 & 715 & 0.466 & 0.552 & 374 & 14.962 \\
5 & - & 32{,}512 & \multicolumn{3}{c}{\emph{TO}} & \multicolumn{3}{c}{\emph{OOM}} & 0.690 & 0.710 & 433 & 18.702 \\
6 & - & 48{,}752 & \multicolumn{3}{c}{\emph{TO}} & \multicolumn{3}{c}{\emph{OOM}} & 0.932 & 0.925 & 486 & 22.442 \\
7 & - & 69{,}632 & \multicolumn{3}{c}{\emph{TO}} & \multicolumn{3}{c}{\emph{TO}} & 1.310 & 1.308 & 530 & 26.183 \\
8 & - & 95{,}732 & \multicolumn{3}{c}{\emph{TO}} & \multicolumn{3}{c}{\emph{TO}} & 1.771 & 1.829 & 716 & 29.923 \\
\bottomrule
\end{tabular}
}
\space
}
\end{table}

\noindent\hfil\begin{minipage}{.85\linewidth}
\subsubsection{Binary Consensus and SIS Infection (E3 and E4)}
In Tables~\ref{tab:e3a-detail} and~\ref{tab:e4-detail}, we show the measurements
for the other two models in Figure~\ref{fig:rq1-build}. For each model we
report the results for CA+AO and CA+AO+SA. For E4 with $k=10$, the full model
has $4.2\times10^6$ transitions.
\end{minipage}\hfil\par

\begin{table}[H]
\centering
\caption{E3: Binary consensus ($h{=}3$, $p_\mathrm{lo}{=}0.9$, $p_\mathrm{hi}{=}0.6$) for CA+AO+SA (E3a) and CA+AO (E3b). For $k=16,\ldots,20$, CA+AO times out, so the reduced state counts and results come from CA+AO+SA.}\label{tab:e3a-detail}\label{tab:e3b-detail}
\setlength{\tabcolsep}{2.6pt}
{\small
\renewcommand{\arraystretch}{1.12}
\maxsizebox{\linewidth}{!}{\begin{tabular}{@{}r rr rrr rrr rrr rrr r@{}}
\toprule
 & \multicolumn{2}{c}{States} & \multicolumn{3}{c}{Unmodified} & \multicolumn{3}{c}{No reduction} & \multicolumn{3}{c}{CA+AO+SA} & \multicolumn{3}{c}{CA+AO} &  \\
\cmidrule(lr){2-3}\cmidrule(lr){4-6}\cmidrule(lr){7-9}\cmidrule(lr){10-12}\cmidrule(lr){13-15}
$k$ & Full & Reduced & Constr. & MC & RSS & Constr. & MC & RSS & Constr. & MC & RSS & Constr. & MC & RSS & Result \\
\midrule
2 & 8 & 6 & 0.024 & 0.012 & 107 & 0.026 & 0.012 & 109 & 0.057 & 0.010 & 111 & 0.054 & 0.010 & 111 & 0.9683 \\
3 & 16 & 8 & 0.037 & 0.017 & 109 & 0.039 & 0.017 & 110 & 0.071 & 0.012 & 111 & 0.065 & 0.012 & 112 & 0.9528 \\
4 & 32 & 10 & 0.061 & 0.036 & 116 & 0.060 & 0.037 & 116 & 0.085 & 0.014 & 116 & 0.079 & 0.014 & 114 & 0.9375 \\
5 & 64 & 12 & 0.129 & 0.054 & 150 & 0.127 & 0.057 & 150 & 0.104 & 0.015 & 118 & 0.096 & 0.015 & 119 & 0.9225 \\
6 & 128 & 14 & 0.328 & 0.181 & 227 & 0.304 & 0.178 & 225 & 0.120 & 0.018 & 119 & 0.125 & 0.018 & 130 & 0.9078 \\
7 & 256 & 16 & 1.181 & 0.528 & 471 & 1.099 & 0.526 & 496 & 0.138 & 0.019 & 132 & 0.159 & 0.020 & 127 & 0.8932 \\
8 & 512 & 18 & 9.392 & 1.977 & 1{,}179 & 8.447 & 2.152 & 1{,}181 & 0.161 & 0.019 & 134 & 0.205 & 0.023 & 139 & 0.8789 \\
9 & - & 20 & \multicolumn{3}{c}{\emph{OOM}} & \multicolumn{3}{c}{\emph{OOM}} & 0.177 & 0.022 & 137 & 0.293 & 0.023 & 182 & 0.8649 \\
10 & - & 22 & \multicolumn{3}{c}{\emph{OOM}} & \multicolumn{3}{c}{\emph{OOM}} & 0.207 & 0.028 & 139 & 0.435 & 0.027 & 192 & 0.8510 \\
11 & - & 24 & \multicolumn{3}{c}{\emph{OOM}} & \multicolumn{3}{c}{\emph{OOM}} & 0.236 & 0.032 & 146 & 0.738 & 0.030 & 252 & 0.8374 \\
12 & - & 26 & \multicolumn{3}{c}{\emph{TO}} & \multicolumn{3}{c}{\emph{TO}} & 0.256 & 0.041 & 164 & 1.763 & 0.036 & 278 & 0.8240 \\
13 & - & 28 & \multicolumn{3}{c}{\emph{TO}} & \multicolumn{3}{c}{\emph{TO}} & 0.290 & 0.048 & 204 & 5.348 & 0.041 & 312 & 0.8108 \\
14 & - & 30 & \multicolumn{3}{c}{\emph{OOM}} & \multicolumn{3}{c}{\emph{OOM}} & 0.331 & 0.055 & 211 & 18.46 & 0.045 & 418 & 0.7979 \\
15 & - & 32 & \multicolumn{3}{c}{\emph{OOM}} & \multicolumn{3}{c}{\emph{OOM}} & 0.384 & 0.055 & 222 & 72.70 & 0.053 & 446 & 0.7851 \\
16 & - & 34 & \multicolumn{3}{c}{\emph{OOM}} & \multicolumn{3}{c}{\emph{OOM}} & 0.426 & 0.064 & 229 & \multicolumn{3}{c}{\emph{TO}} & 0.7725 \\
17 & - & 36 & \multicolumn{3}{c}{\emph{OOM}} & \multicolumn{3}{c}{\emph{OOM}} & 0.463 & 0.073 & 233 & \multicolumn{3}{c}{\emph{TO}} & 0.7602 \\
18 & - & 38 & \multicolumn{3}{c}{\emph{OOM}} & \multicolumn{3}{c}{\emph{OOM}} & 0.504 & 0.082 & 244 & \multicolumn{3}{c}{\emph{TO}} & 0.7480 \\
19 & - & 40 & \multicolumn{3}{c}{\emph{OOM}} & \multicolumn{3}{c}{\emph{OOM}} & 0.589 & 0.103 & 267 & \multicolumn{3}{c}{\emph{TO}} & 0.7360 \\
20 & - & 42 & \multicolumn{3}{c}{\emph{OOM}} & \multicolumn{3}{c}{\emph{OOM}} & 0.629 & 0.107 & 270 & \multicolumn{3}{c}{\emph{TO}} & 0.7243 \\
\bottomrule
\end{tabular}
}
\space
}
\end{table}

\begin{table}[H]
\centering
\caption{E4: SIS infection ($h{=}3$, $\beta_0{=}0.2$, $\beta_1{=}0.6$, $\gamma_0{=}0.5$, $\gamma_1{=}0.1$) for CA+AO+SA (E4a) and CA+AO (E4b).}\label{tab:e4-detail}
\setlength{\tabcolsep}{2.6pt}
{\small
\renewcommand{\arraystretch}{1.12}
\maxsizebox{\linewidth}{!}{\begin{tabular}{@{}r rr rrr rrr rrr rrr r@{}}
\toprule
 & \multicolumn{2}{c}{States} & \multicolumn{3}{c}{Unmodified} & \multicolumn{3}{c}{No reduction} & \multicolumn{3}{c}{CA+AO+SA} & \multicolumn{3}{c}{CA+AO} &  \\
\cmidrule(lr){2-3}\cmidrule(lr){4-6}\cmidrule(lr){7-9}\cmidrule(lr){10-12}\cmidrule(lr){13-15}
$k$ & Full & Reduced & Constr. & MC & RSS & Constr. & MC & RSS & Constr. & MC & RSS & Constr. & MC & RSS & Result \\
\midrule
2 & 8 & 6 & 0.023 & 0.011 & 107 & 0.024 & 0.011 & 108 & 0.054 & 0.010 & 110 & 0.053 & 0.009 & 110 & 0.4336 \\
4 & 32 & 10 & 0.034 & 0.014 & 108 & 0.035 & 0.015 & 109 & 0.071 & 0.009 & 117 & 0.073 & 0.010 & 118 & 0.2600 \\
6 & 128 & 14 & 0.072 & 0.024 & 119 & 0.077 & 0.024 & 131 & 0.093 & 0.010 & 131 & 0.103 & 0.015 & 130 & 0.1643 \\
8 & 512 & 18 & 0.280 & 0.073 & 217 & 0.282 & 0.075 & 212 & 0.126 & 0.011 & 129 & 0.153 & 0.011 & 131 & 0.1049 \\
10 & 2{,}048 & 22 & 3.030 & 0.617 & 821 & 3.044 & 0.614 & 833 & 0.141 & 0.011 & 133 & 0.226 & 0.011 & 162 & 0.0671 \\
12 & - & 26 & \multicolumn{3}{c}{\emph{OOM}} & \multicolumn{3}{c}{\emph{OOM}} & 0.161 & 0.011 & 136 & 0.475 & 0.011 & 199 & 0.0430 \\
14 & - & 30 & \multicolumn{3}{c}{\emph{OOM}} & \multicolumn{3}{c}{\emph{OOM}} & 0.203 & 0.012 & 171 & 2.268 & 0.011 & 272 & 0.0275 \\
16 & - & 34 & \multicolumn{3}{c}{\emph{OOM}} & \multicolumn{3}{c}{\emph{OOM}} & 0.214 & 0.012 & 189 & 26.14 & 0.011 & 402 & 0.0176 \\
\bottomrule
\end{tabular}
}
\space
}
\end{table}

\par\addvspace{.75\baselineskip}\noindent
\begin{minipage}[t]{.375\linewidth}\vspace{0pt}\raggedright
\subsubsection{Aloha Backoff Results (E10)}\label{app:e10-results}

In Table~\ref{tab:e10-detail}, we compare \Unmod{}, \NoRed{},
CA alone and CA+AO for the Aloha backoff model. We use the protocol
parameters and query of Appendix~\ref{app:setup-details}. For the reduced
configurations, we use Relaxed mode and keep the whole set $H=\{2,\ldots,n\}$.
Each configuration that completes its first attempt also completes the remaining
19 attempts. Furthermore, CA alone and CA+AO give exactly the same numerical
result for each of $n=3,4,5,6$, which are the sizes solved by both.
All eight failures occur during construction.

The additional experiments for Aloha with an 8\,GB heap are described in Appendix~\ref{app:e10-heap-checks}.
\end{minipage}\hfill
\begin{minipage}[t]{.60\linewidth}\vspace{0pt}\setlength{\intextsep}{0pt}
\begin{table}[H]
\centering
\caption{E10: Aloha backoff, with $n$ users and $k=n-1$ symmetric players.}
\label{tab:e10-detail}
\setlength{\tabcolsep}{3.1pt}
{\footnotesize
\maxsizebox{\linewidth}{!}{
\begin{tabular}{@{}rrl rrrrrrr r@{}}
\toprule
$n$ & $k$ & Config. & States & Choices & Constr. & MC & Total & RSS & Result & Attempts \\
\midrule
3 & 2 & Unmodified & 16{,}460 & 16{,}528 & 0.303 & 0.514 & 0.823 & 327 & 0.979536 & 20/20 \\
3 & 2 & No reduction & 16{,}460 & 16{,}528 & 0.304 & 0.522 & 0.827 & 323 & 0.979536 & 20/20 \\
3 & 2 & CA & 8{,}975 & 9{,}022 & 0.369 & 0.346 & 0.723 & 302 & 0.979536 & 20/20 \\
3 & 2 & CA+AO & 8{,}975 & 9{,}015 & 0.383 & 0.356 & 0.732 & 294 & 0.979536 & 20/20 \\
\addlinespace
4 & 3 & Unmodified & 181{,}334 & 181{,}718 & 2.087 & 4.253 & 6.329 & 679 & 0.894958 & 20/20 \\
4 & 3 & No reduction & 181{,}334 & 181{,}718 & 2.086 & 4.165 & 6.279 & 679 & 0.894958 & 20/20 \\
4 & 3 & CA & 38{,}949 & 39{,}094 & 1.039 & 1.074 & 2.115 & 406 & 0.894958 & 20/20 \\
4 & 3 & CA+AO & 38{,}949 & 39{,}051 & 1.112 & 1.075 & 2.183 & 407 & 0.894958 & 20/20 \\
\addlinespace
5 & 4 & Unmodified & - & - & - & - & \emph{OOM} & - & - & 0/1 \\
5 & 4 & No reduction & - & - & - & - & \emph{OOM} & - & - & 0/1 \\
5 & 4 & CA & 136{,}597 & 136{,}983 & 3.457 & 3.380 & 6.832 & 611 & 0.690720 & 20/20 \\
5 & 4 & CA+AO & 136{,}597 & 136{,}816 & 3.598 & 3.360 & 6.949 & 625 & 0.690720 & 20/20 \\
\addlinespace
6 & 5 & Unmodified & - & - & - & - & \emph{OOM} & - & - & 0/1 \\
6 & 5 & No reduction & - & - & - & - & \emph{OOM} & - & - & 0/1 \\
6 & 5 & CA & 411{,}419 & 412{,}353 & 13.55 & 11.91 & 25.47 & 1{,}198 & 0.409928 & 20/20 \\
6 & 5 & CA+AO & 411{,}419 & 411{,}836 & 14.03 & 10.84 & 24.91 & 1{,}202 & 0.409928 & 20/20 \\
\addlinespace
7 & 6 & Unmodified & - & - & - & - & \emph{OOM} & - & - & 0/1 \\
7 & 6 & No reduction & - & - & - & - & \emph{OOM} & - & - & 0/1 \\
7 & 6 & CA & - & - & - & - & \emph{OOM} & - & - & 0/1 \\
7 & 6 & CA+AO & - & - & - & - & \emph{OOM} & - & - & 0/1 \\
\bottomrule
\end{tabular}
\space
}
}
\end{table}
\end{minipage}\par

\par\addvspace{.75\baselineskip}\noindent
\begin{minipage}[t]{.375\linewidth}\vspace{0pt}\raggedright
\subsubsection{Unbounded Expected Reachability Rewards (E3 and E8)}\label{app:unbounded-details}

The total times are shown in Table~\ref{tab:unbounded-main}; here we show the
construction and model checking times for the unbounded expected reachability
reward queries covered by
Corollary~\ref{cor:quotient-unbounded} on binary consensus (E3) and
two-group consensus (E8). We use the reachability reward query
$\langle\!\langle C \rangle\!\rangle\,\mathrm{R}^{\mathit{steps}}_{\min=?}[\mathrm{F}\,\mathit{goal}]$
with reward~$1$ in every state, which satisfies the positivity assumption of
Corollary~\ref{cor:quotient-unbounded}. We use the default relative convergence
threshold of $10^{-6}$. PRISM-games runs value iteration twice, once to obtain
an initial upper bound (at most 33 iterations) and a second time to compute the
value (at most 24 iterations). In
Table~\ref{tab:unbounded}, the reduced configuration is CA+AO+SA for E3 and CA+AO for
E8, since successor aggregation requires a single set of orbit players
(Appendix~\ref{app:succagg-example}).
\end{minipage}\hfill
\begin{minipage}[t]{.60\linewidth}\vspace{0pt}\setlength{\intextsep}{0pt}
\begin{table}[H]
\centering
\caption{Construction and model checking times for unbounded expected
reachability reward queries on E3 and E8
(Corollary~\ref{cor:quotient-unbounded}), medians over 20 executions.}
\label{tab:unbounded}
\setlength{\tabcolsep}{1.25pt}
{\footnotesize
\maxsizebox{\linewidth}{!}{\begin{tabular}{@{}ll rrr rrr@{}}
\toprule
 &  & \multicolumn{3}{c}{Constr.} & \multicolumn{3}{c}{MC} \\
\cmidrule(lr){3-5}\cmidrule(lr){6-8}
Model & Instance & Unmodified & No red. & Reduced & Unmodified & No red. & Reduced \\
\midrule
E3 & $k{=}2$ & 0.025 & 0.026 & 0.057 & 0.030 & 0.030 & 0.023 \\
E3 & $k{=}3$ & 0.038 & 0.038 & 0.072 & 0.047 & 0.047 & 0.030 \\
E3 & $k{=}4$ & 0.059 & 0.058 & 0.082 & 0.106 & 0.102 & 0.034 \\
E3 & $k{=}5$ & 0.126 & 0.130 & 0.102 & 0.370 & 0.394 & 0.051 \\
E3 & $k{=}6$ & 0.324 & 0.308 & 0.125 & 1.305 & 1.275 & 0.061 \\
E3 & $k{=}7$ & 1.185 & 1.107 & 0.141 & 4.002 & 4.070 & 0.063 \\
E3 & $k{=}8$ & 9.680 & 8.566 & 0.158 & 17.10 & 18.27 & 0.088 \\
\addlinespace
E8 & $2{\times}2$ & 0.088 & 0.090 & 0.105 & 0.307 & 0.315 & 0.127 \\
E8 & $3{\times}3$ & 0.836 & 0.762 & 0.252 & 4.920 & 4.863 & 0.675 \\
E8 & $4{\times}4$ & \emph{OOM} & \emph{OOM} & 1.216 & \emph{OOM} & \emph{OOM} & 1.660 \\
E8 & $5{\times}5$ & \emph{TO} & \emph{TO} & 36.65 & \emph{TO} & \emph{TO} & 5.091 \\
E8 & $6{\times}4$ & \emph{TO} & \emph{TO} & 20.63 & \emph{TO} & \emph{TO} & 4.278 \\
E8 & $8{\times}3$ & \emph{TO} & \emph{TO} & 38.52 & \emph{TO} & \emph{TO} & 3.636 \\
\bottomrule
\end{tabular}
}
\space
}
\end{table}
\end{minipage}\par

\begin{multicols}{2}

\subsection{Applicability and Checks (RQ2)}\label{app:applicability-results}
The model sizes are shown in Table~\ref{tab:applicability-main}. In Table~\ref{tab:applicability}, we show the numerical results and the
outcomes of the checks we perform for E5, E6 and E7. The checks determine
which techniques we can apply to each model, and we refer to the
configuration that uses these techniques as Reduced. The results obtained
for \Unmod{} and \NoRed{} agree with those obtained for the reduced models.

\begin{table}[H]
\centering
\caption{Numerical results and the outcomes of the checks we perform for E5, E6 and E7.}
\label{tab:applicability}
\label{tab:e5-detail}
\setlength{\tabcolsep}{1.3pt}
{\footnotesize
\begin{tabular}{@{}l c r ccc@{}}
\toprule
 &  &  & \multicolumn{3}{c}{Validation mode} \\
\cmidrule(lr){4-6}
Model & Solver & Result & Default & Relaxed & Strict \\
\midrule
\texttt{rps3} & VI & 20.000 & $\checkmark$ & $\checkmark$ & $\checkmark$ \\
\texttt{medium\_access3} & EQ-Z3 & 5.400 & $\checkmark$ & $\checkmark$ & $\checkmark$ \\
\texttt{medium\_access\_count3} & EQ-Z3 & 1.466 & $\checkmark$ & $\checkmark$ & $\checkmark$ \\
\texttt{aloha\_backoff3} & VI & 0.980 & $\checkmark$ & $\checkmark$ & rej \\
\texttt{public\_good\_k2} & VI & 4.000 & $\checkmark$ & $\checkmark$ & rej \\
\texttt{public\_good\_k3} & VI & 6.000 & $\checkmark$ & $\checkmark$ & rej \\
\texttt{public\_good\_k4} & VI & 8.000 & $\checkmark$ & $\checkmark$ & rej \\
\texttt{user-centric} & VI & 2.000 & $\checkmark$ (disabled) & rej & rej \\
E6 grid patrol ($k{=}6$) & VI & 45.000 & $\checkmark$ & - & - \\
\bottomrule
\end{tabular}
\space
}
\par\smallskip {\footnotesize $\checkmark$ = accepted; rej = check rejection; - = not measured; VI = value iteration; EQ-Z3 = equilibrium computation with Z3.}
\end{table}

In Relaxed mode, the model checking time for the \texttt{public\_good}-based
models is lower for the reduced configuration for all three values of~$k$.
When $k=4$, it is 8.71\,s for \Unmod{}, 8.77\,s for \NoRed{}
and 0.66\,s for the reduced configuration.

\smallskip\noindent\textbf{Grid patrol variant (E6).}
For two defenders with restricted actions, grouping players by enabled action types partitions the defenders, at each state, into a fully enabled player group and a restricted one. Choices drop from 2{,}625 to 1{,}575 when $k=4$, from 13{,}125 to 3{,}675 when $k=5$, and from 65{,}625 to 7{,}350 when $k=6$, with matching results. \Unmod{} times out for $k \geq 7$, whereas \NoRed{} completes up to $k=8$. The reduced configuration completes up to $k=9$.

\smallskip\noindent\textbf{Two-group consensus (E8).}
In Table~\ref{tab:e8-detail}, we show the results for E8. Its last column
shows the number of coalition joint action profiles in the initial state,
where all players in each set have the same local state. The other columns
refer to the whole model. The results agree for the two instances solved by
\Unmod{}, \NoRed{} and CA+AO. Note that $8{\times}3$ takes longer to construct
than $6{\times}4$ (38.53\,s vs.\ 20.77\,s) even though it has fewer choices
(36{,}960 vs.\ 42{,}336); this is because successor aggregation is not used
on two-group models and the extra player increases the number of concrete
outcome combinations enumerated across the choices (about $7.70\times 10^6$ vs.\
$5.36\times 10^6$).

\end{multicols}

\begin{table}[H]
\centering
\caption{E8: Two-group consensus ($h{=}3$).}\label{tab:e8-detail}
\setlength{\tabcolsep}{3.5pt}
{\footnotesize
\maxsizebox{\linewidth}{!}{
\begin{tabular}{@{}rr rr rr rrr rr@{}}
\toprule
 &  & \multicolumn{2}{c}{States} & \multicolumn{2}{c}{Choices} & \multicolumn{3}{c}{Constr.} &  &  \\
\cmidrule(lr){3-4}\cmidrule(lr){5-6}\cmidrule(lr){7-9}
$k_A$ & $k_B$ & Full & CA+AO & Full & CA+AO & Unmodified & No reduction & CA+AO & Result & Coalition profiles \\
\midrule
2 & 2 & 32 & 18 & 2{,}304 & 840 & 0.096 & 0.093 & 0.103 & 0.896 & $36\to 18$ \\
3 & 3 & 128 & 32 & 55{,}296 & 4{,}480 & 0.840 & 0.775 & 0.252 & 0.848 & $216\to 40$ \\
4 & 4 & - & 50 & - & 17{,}640 & \emph{OOM} & \emph{OOM} & 1.209 & 0.803 & $1{,}296\to 75$ \\
5 & 5 & - & 72 & - & 56{,}448 & \emph{TO} & \emph{TO} & 37.16 & 0.760 & $7{,}776\to 126$ \\
6 & 4 & - & 70 & - & 42{,}336 & \emph{TO} & \emph{TO} & 20.77 & 0.746 & $5{,}184\to 105$ \\
8 & 3 & - & 72 & - & 36{,}960 & \emph{TO} & \emph{TO} & 38.53 & 0.706 & $6{,}912\to 90$ \\
\bottomrule
\end{tabular}
\space
}
}
\end{table}

\begin{multicols}{2}

\subsection{Ablation (RQ3)}\label{app:e3-ablation}

\subsubsection{Binary Consensus (E3): Scaling Ablation}
Here we compare CA, CA+SA, CA+AO and CA+AO+SA on binary consensus (E3) for
$k=4,8,12,16,20$, to see how the benefits of AO and SA change as $k$ increases.
We use the bounded reachability query and parameters of E3 ($h=3$,
$p_{\mathrm{lo}}=0.9$, $p_{\mathrm{hi}}=0.6$), together with the 300\,s
timeout, 1\,GB heap limit and experimental setup of Section~\ref{sec:exp-setup}.

When AO is not used, the number of joint action profiles available at each
state is $2^{k+1}$, which for $k\geq15$ is larger than the default limit of
50{,}000 for using SA. This means that, if the construction reached the point
where the successor states are computed, it would construct each successor
explicitly even if we had selected SA. Consequently, we do not apply this limit
when comparing CA+SA with CA+AO+SA, but retain the other checks in SA. For $k=12$, however, the number of joint action profiles per
state is 8{,}192, and therefore below the default limit of 50{,}000, which means
that the $25.5\times$ comparison at this size is not affected by whether we
apply this limit.

In Table~\ref{tab:e3-scaling-detail}, we show the complete measurements for Figure~\ref{fig:rq3-scaling}.
The values computed by the successful configurations agree exactly for each
of $k=4,8,12,16$. For $k=20$, we only have a result for CA+AO+SA and therefore
cannot compare values.
For CA+AO when $k=16$, 14 of 20 attempts complete, with a median total runtime
of 289.67\,s; the remaining six time out. Note that in E3b (Table~\ref{tab:e3b-detail}), which comes from a separate set
of experiments, the first attempt of CA+AO times out when $k=16$ and so we do not repeat
it (Section~\ref{sec:exp-setup}).

In a state where $q$ coalition players have value~$1$ and $k-q$ have value~$0$,
each player has two actions, so the two player groups contribute $q+1$ and
$k-q+1$ representatives (Section~\ref{sec:tool-support}). As a result, we
obtain $(q+1)(k-q+1)$ representatives for the $2^k$ coalition joint action
profiles.

For a fixed value of the shared binary variable and a fixed adversary action, summing over $q=0,\ldots,k$ gives
$\binom{k+3}{3}$ coalition action representatives. There are two values
for this variable and two for the adversary action, so with all three techniques the
total number of choices is $4\binom{k+3}{3}$. This is also the number we measure
for every tested~$k$. CA+SA has the same $2(k+1)$ representative states, but
keeps all $2^k$ coalition action profiles at each state. Each can be combined
with either of the two adversary actions, so there are $4(k+1)2^k$ choices in total.

\begin{table*}[t]
\centering
\caption{Complete E3 scaling ablation measurements.}
\label{tab:e3-scaling-detail}
\setlength{\tabcolsep}{3pt}
{\footnotesize
\begin{tabular}{@{}rlrrrrrrrrr@{}}
\toprule
$k$ & Config. & States & Choices & Trans. & Constr. & MC & Total & RSS & Result & Attempts \\
\midrule
4 & CA & 10 & 320 & 960 & 0.093 & 0.018 & 0.111 & 117 & 0.937520 & 20/20 \\
4 & CA+SA & 10 & 320 & 960 & 0.105 & 0.018 & 0.121 & 116 & 0.937520 & 20/20 \\
4 & CA+AO & 10 & 140 & 420 & 0.084 & 0.014 & 0.098 & 116 & 0.937520 & 20/20 \\
4 & CA+AO+SA & 10 & 140 & 420 & 0.091 & 0.014 & 0.105 & 116 & 0.937520 & 20/20 \\
8 & CA & 18 & 9{,}216 & 46{,}080 & 0.513 & 0.088 & 0.601 & 243 & 0.878943 & 20/20 \\
8 & CA+SA & 18 & 9{,}216 & 46{,}080 & 0.374 & 0.104 & 0.485 & 200 & 0.878943 & 20/20 \\
8 & CA+AO & 18 & 660 & 3{,}300 & 0.210 & 0.023 & 0.231 & 139 & 0.878943 & 20/20 \\
8 & CA+AO+SA & 18 & 660 & 3{,}300 & 0.167 & 0.019 & 0.188 & 137 & 0.878943 & 20/20 \\
12 & CA & - & - & - & - & - & \emph{TO} & - & - & 0/1 \\
12 & CA+SA & 26 & 212{,}992 & 1{,}490{,}944 & 6.262 & 1.432 & 7.701 & 624 & 0.824027 & 20/20 \\
12 & CA+AO & 26 & 1{,}820 & 12{,}740 & 1.784 & 0.035 & 1.819 & 277 & 0.824027 & 20/20 \\
12 & CA+AO+SA & 26 & 1{,}820 & 12{,}740 & 0.261 & 0.041 & 0.302 & 167 & 0.824027 & 20/20 \\
16 & CA & - & - & - & - & - & \emph{OOM} & - & - & 0/1 \\
16 & CA+SA & - & - & - & - & - & \emph{TO} & - & - & 0/1 \\
16 & CA+AO & 34 & 3{,}876 & 34{,}884 & 289.61 & 0.054 & 289.67 & 634 & 0.772541 & 14/20 \\
16 & CA+AO+SA & 34 & 3{,}876 & 34{,}884 & 0.420 & 0.063 & 0.485 & 233 & 0.772541 & 20/20 \\
20 & CA & - & - & - & - & - & \emph{OOM} & - & - & 0/1 \\
20 & CA+SA & - & - & - & - & - & \emph{OOM} & - & - & 0/1 \\
20 & CA+AO & - & - & - & - & - & \emph{TO} & - & - & 0/1 \\
20 & CA+AO+SA & 42 & 7{,}084 & 77{,}924 & 0.646 & 0.103 & 0.746 & 269 & 0.724272 & 20/20 \\
\bottomrule
\end{tabular}
\space
\space\space
}
\end{table*}

In each completed CA+SA or CA+AO+SA construction in Table~\ref{tab:e3-scaling-detail},
we computed the successors explicitly for $4(k+1)$ joint actions and used
aggregation for all the others, and the limit on the number of joint actions
never prevented aggregation.

\subsubsection{Public Good Ablation (E7)}\label{app:e7-ablation}

In Table~\ref{tab:e7-ablation}, we compare CA and CA+AO using the E7 models
and query, for $k=2,3,4$. Both
configurations use Relaxed mode, with successor aggregation disabled. The model
parameters are $k_{\max}=3$, $h=5$, $e_{\max}=e_{\mathit{init}}=2$,
$f_{\mathrm{lo}}=1.5$ and $f_{\mathrm{hi}}=2.5$.

\begin{table}[H]
\centering
\caption{E7 ablation with successor aggregation disabled.}
\label{tab:e7-ablation}
\setlength{\tabcolsep}{3.5pt}
{\footnotesize
\begin{tabular}{@{}r r rr rr r@{}}
\toprule
 &  & \multicolumn{2}{c}{Choices} & \multicolumn{2}{c}{Total} &  \\
\cmidrule(lr){3-4}\cmidrule(lr){5-6}
$k$ & States & CA & CA+AO & CA & CA+AO & Speedup \\
\midrule
2 & 77 & 1{,}930 & 1{,}670 & 0.189 & 0.182 & 1.04$\times$ \\
3 & 111 & 13{,}862 & 8{,}522 & 0.543 & 0.425 & 1.28$\times$ \\
4 & 337 & 179{,}138 & 80{,}308 & 3.177 & 1.729 & 1.84$\times$ \\
\bottomrule
\end{tabular}
\space
}
\end{table}

Both configurations complete all 20 attempts for every size and compute the same
expected reward: 4, 6 and 8 for $k=2,3$ and~$4$, respectively.

\subsection{Additional Experiments with Larger Resource Limits}
\label{app:resource-limits}

\subsubsection{Binary Consensus, SIS Infection and Two-Group Consensus (E3, E4 and E8)}

Here we test two limits of the Java heap (1\,GB and 8\,GB) on binary consensus (E3, for
$k=8,9,10,12$), SIS infection (E4, for $k=10,12,14$) and two-group consensus
(E8, for $3{\times}3$, $4{\times}4$ and $5{\times}5$). We follow the same
300\,s timeout and experimental setup as in Section~\ref{sec:exp-setup}.

{\emergencystretch=1em
On the largest tested instance of each comparison where both configurations
complete, the speedups from adding AO are similar for 1\,GB and 8\,GB heaps:
$29.77\times$ and $29.10\times$ from CA to CA+AO on E3 when $k=10$,
$24.95\times$ and $25.57\times$ from CA+SA to CA+AO+SA on E3 when $k=12$,
and $15.41\times$ and $15.07\times$ from CA to CA+AO on E8 for $4{\times}4$.
Furthermore, for $5{\times}5$ in E8, CA times out with both heap limits, whereas
CA+AO completes all 20 attempts in each case, with median total
runtimes of 38.01\,s and 37.32\,s for 1\,GB and 8\,GB, respectively.\par}

{\emergencystretch=1em
With an 8\,GB heap, \Unmod{} and \NoRed{} also complete E3 when $k=9$
(118.13\,s and 109.04\,s, respectively), whereas both run out of memory with
1\,GB. On the first tested instances where they time out with a 300\,s limit
and an 8\,GB heap ($k=10$ in E3, $k=14$ in E4 and $5{\times}5$ in E8), we also
ran one attempt per configuration with a 1{,}800\,s timeout: \Unmod{} and
\NoRed{} run out of memory on E3 and E4, whereas on E8 they and CA still time
out while CA+AO completes in 37.502\,s.\par}

\subsubsection{Aloha Backoff (E10)}\label{app:e10-heap-checks}

The out-of-memory errors in the main experiment do not tell us whether the same
instances can be solved by allowing more memory. To examine this, we have
run additional checks on the same EC2 instance, increasing the Java heap
to 8\,GB, with one attempt per configuration and time limit (not included in
the medians of the main experiment). With a 300\,s timeout and $n=5$, \Unmod{}
and \NoRed{} construct 2{,}000{,}324 states and complete in 90.29\,s
(5{,}241\,MiB RSS) and 86.61\,s (5{,}786\,MiB), respectively, whereas CA+AO
constructs 136{,}597 states and completes in 7.679\,s (1{,}016\,MiB); all
three give 0.690720. For $n=6$, \Unmod{} and \NoRed{} time out with a
300\,s limit and run out of memory when allowed 3{,}600\,s (8{,}732\,MiB and
8{,}604\,MiB). For $n=7$, \Unmod{} and \NoRed{} again time out with a 300\,s limit. On the
other hand, CA+AO constructs 1{,}104{,}157 states and completes in 84.40\,s
(5{,}287\,MiB); the result is 0.175088. All these failures occur during construction.

\end{multicols}
\endgroup
\space
\space
\end{document}